%% file: main.tex
\documentclass[sigconf, nonacm]{acmart}

\usepackage{pvldb}

\usepackage{tikz}
\usetikzlibrary{positioning,calc,shapes}
\usepackage{xcolor}
\usepackage{colortbl}
\usepackage{booktabs}
\usepackage{array}
\usepackage{balance}
\usepackage{algorithm}
\usepackage{algpseudocode}
\usepackage{soul} 

\newif\ifextended
\extendedtrue

\newcommand{\fullproof}[1]{\ifextended\ The full proof is in Appendix~\ref{#1}.\else\ The full proof is in the extended version.\fi}
\definecolor{figblue}{HTML}{2A78D6}
\definecolor{figorange}{HTML}{EB6834}
\newcommand{\M}{M}
\newcommand{\MS}{M^{S}}
\newcommand{\mergef}{\mu}
\newcommand{\base}{B}
\newcommand{\src}{\mathrm{src}}
\newcommand{\SCR}{\mathrm{SCR}}
\newcommand{\OPT}{\mathrm{OPT}}
\newcommand{\W}{W}

\renewcommand\vldbdoi{XX.XX/XXX.XX}
\renewcommand\vldbpages{XXX-XXX}
\renewcommand\vldbavailabilityurl{https://github.com/jasontangzs0/swoosh-across-sources-code}

\begin{document}
\title{Swoosh Across Sources: Generic Entity Resolution over Duplicate-Free Data Sources}

\author{Mayank Kejriwal}
\affiliation{%
  \institution{University of Southern California}
  \city{Los Angeles}
  \country{USA}
}
\email{mkejriwa@usc.edu}

\author{Zhisheng Tang}
\affiliation{%
  \institution{University of Southern California}
  \city{Los Angeles}
  \country{USA}
}
\email{zhisheng@usc.edu}

\begin{abstract}
Entity resolution (ER) is a key step in data integration, where it identifies the records that describe the same real-world entity. Data integration often combines multiple sources that are each free of duplicates, such as product catalogues or knowledge bases, so a resolved entity should hold at most one record from each source. Swoosh is a generic framework for ER that treats the match and merge functions as black boxes and merges records until no further merges apply. Its guarantee is an answer that does not depend on the order of comparisons, provided the match and merge functions satisfy four properties. We study generic ER over $K$ duplicate-free sources, a setting Swoosh does not cover because the one-record-per-source rule breaks one of those properties. We ask when the answer is unique, and how good it is. With Boolean matches, it is unique exactly when no record can come to match two records of one source. With scored matches, merging only mutual-best pairs gives a unique answer whenever merges never raise similarity and no scores tie. When two merged records are as similar as their closest parts, this answer attains at least $1/K$ of the best total similarity, a tight factor, while finding the best is NP-hard for three or more sources. We also refute a published guarantee of $1/2$ and give an algorithm that never compares records the sources rule out. Experiments on benchmarks with up to 26 sources provide strong support for the theory.
\end{abstract}

\maketitle

\pagestyle{plain}{\small\noindent\textbf{Code and results:} \url{\vldbavailabilityurl}\par}

\section{Introduction}
\label{sec:intro}

Entity resolution (ER), also known as record linkage or duplicate detection, identifies the records that describe the same real-world entity and merges them. It is one of the basic steps of data integration and cleaning~\cite{Elmagarmid2007Survey,Christen2012DataMatching,GetoorM12tutorial,DongSrivastava2015BDI,Christophides2021EndToEnd,binette2022almost,Kejriwal2026Overview}. A large share of practical ER does not start from one dirty table, but from several sources that are each free of duplicates, a setting known as \textit{clean-clean ER} in the specific case of two sources~\cite{Papadakis2011CleanClean,Papadakis2022EDBT,Papadakis2023VLDBJ}. Many applications exist in the real world. Product catalogues and review sites avoid duplicate pages~\cite{GemmellRubinsteinChandra2011,Zhang2015Multipartite}, knowledge-graph pipelines deduplicate each source before integrating it~\cite{Saeedi2018FAMER,Saeedi2020Incremental}, and multi-party record linkage assumes that every party's database is already clean~\cite{Vatsalan2020Incremental,Christen2020LinkingSensitive}. In each of these settings, a resolved entity should hold at most one record from each source, a requirement denoted as \emph{source-consistency}. 

The decision whether two records match is made by rules~\cite{Fan2009MatchingRules}, learned models~\cite{Konda2016Magellan,Mudgal2018DeepER,Li2020Ditto} or, increasingly, foundation models~\cite{Narayan2022Foundation,Pires2026StrongMatchers}, and a separate step turns these pairwise decisions into entities~\cite{Hassanzadeh2009Clustering,Saeedi2017ADBIS}. 
Most of this work is empirical, and theory is much thinner, mainly addressing the blocking stage of ER e.g., the hardness and approximation of Sorted Neighborhood~\cite{KejriwalMiranker2015SNComplexity} and the learning of disjunctive blocking schemes~\cite{KejriwalMiranker2013ICDM,KejriwalMiranker2015DNFBSL,Kejriwal2021DNFBlocking}. Blocking is the first of two steps in a typical two-step ER pipeline. Given $n$ records, comparing every pair with the match function requires $\binom{n}{2}$ evaluations, so blocking instead selects a set $H$ of candidate pairs, usually those that share a blocking key. Each record is mapped to one or more keys, and a pair enters $H$ when its two records share a key. The number of match evaluations then falls from $\binom{n}{2}$ to $|H|$, at the risk of missing matches whose records share no key.

This paper adds to the theory of the matching and merging step. A \emph{match function} decides whether two records describe the same real-world entity, and a \emph{merge function} combines two matching records into one. A fundamental and well-studied formalisation of that step is the generic ER framework of Swoosh~\cite{BenjellounGMSWW09swoosh}. It treats the match function and the merge function as black boxes and identifies four properties, Idempotence, Commutativity, Associativity and Representativity (ICAR), under which the result of ER is unique, does not depend on the order of comparisons, and is computed by the R-Swoosh algorithm with an optimal number of comparisons. The framework has been extended to distributed computation~\cite{BenjellounGGKLMT07dswoosh}, evolving rules~\cite{WhangG10evolving}, joint resolution of several entity types~\cite{WhangG12joint} and negative rules~\cite{WhangBG09negative}, and has also been given algebraic foundations~\cite{SidloMLB14theoretical,GuoBKBL23generic}.

Source-consistency does not fit this framework. Representativity says that a merged record matches every record that its parts matched. Once a merge uses up a source, the merged record can no longer absorb another record of that source, even if one of its parts matched it, so Representativity fails and the guarantees of Swoosh no longer apply. Practitioners instead keep clusters source-consistent with heuristics~\cite{Nentwig2016Holistic,Saeedi2018CLIP,Lerm2021MSCDAP}, with greedy multi-partite matching~\cite{Zhang2015Multipartite}, or by matching one pair of sources at a time~\cite{Vatsalan2020Incremental,Papadakis2023VLDBJ}, and they report that the results depend on the order in which sources and records are processed~\cite{Saeedi2020Incremental,Vatsalan2020Incremental}. Declarative ER can state the constraint~\cite{ArasuReSuciu2009Dedupalog,WhangBG09negative,BurdickEtAl2015ICDT,BienvenuCimaGutierrez2022LACE}, but it accepts that the answer may not be unique and does not say when it is. Finding the best source-consistent clustering is NP-hard from three sources~\cite{Bruckner2012ColorfulComponents}, and the published approximation guarantee for greedy multi-partite matching~\cite{Zhang2015Multipartite} turns out to be false, as we show. To our knowledge, no prior work characterises when ER over several duplicate-free sources has a unique answer, or how good the answer of a simple algorithm is.

In this paper we rebuild the Swoosh theory for $K$ duplicate-free sources. We add sources to the model through a \emph{source-aware match}, which allows a merge only when the result holds at most one record per source. We define a \emph{source-consistent resolution} as a partition of the records into entities that can be built by such merges and admit no further merge, and we ask two questions about it, when it is unique and how good it is. The central object of the answer is the \emph{fork}, a record that matches two records of the same source.

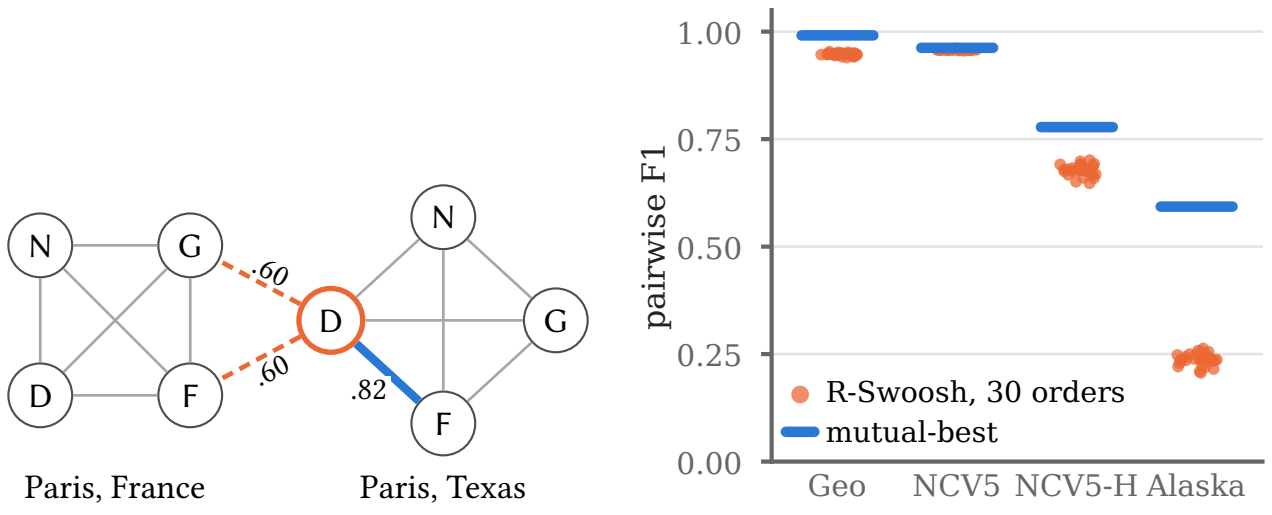
\begin{figure}[t]
\centering
\begin{minipage}[b]{0.47\columnwidth}
\centering
\begin{tikzpicture}[x=0.62cm,y=0.62cm,
  rec/.style={circle,draw=black!70,fill=white,inner sep=0pt,minimum size=12pt,font=\fontsize{6.5}{7}\selectfont\sffamily},
  same/.style={draw=black!35,line width=0.5pt},
  wrong/.style={draw=figorange,line width=0.9pt,dash pattern=on 2.2pt off 1.4pt},
  best/.style={draw=figblue,line width=1.6pt},
  lab/.style={font=\fontsize{6}{7}\selectfont,fill=white,inner sep=0.6pt}]
  \node[rec] (fN) at (0,1.6) {N};
  \node[rec] (fD) at (0,0) {D};
  \node[rec] (fG) at (1.6,1.6) {G};
  \node[rec] (fF) at (1.6,0) {F};
  \node[rec,draw=figorange,line width=1pt] (tD) at (3.1,0.8) {D};
  \node[rec] (tN) at (4.3,1.9) {N};
  \node[rec] (tF) at (4.3,-0.3) {F};
  \node[rec] (tG) at (5.5,0.8) {G};
  \foreach \a/\b in {fN/fD,fN/fG,fN/fF,fD/fG,fD/fF,fG/fF,tN/tF,tN/tG,tF/tG,tD/tN,tD/tG} \draw[same] (\a)--(\b);
  \draw[wrong] (tD)--node[lab,above,sloped,pos=0.45]{.60}(fG);
  \draw[wrong] (tD)--node[lab,below,sloped,pos=0.45]{.60}(fF);
  \draw[best] (tD)--node[lab,below left=-1pt,pos=0.55]{.82}(tF);
  \node[font=\fontsize{6.5}{7}\selectfont] at (0.8,-1.0) {Paris, France};
  \node[font=\fontsize{6.5}{7}\selectfont] at (4.3,-1.0) {Paris, Texas};
\end{tikzpicture}
\par\smallskip{\small\bfseries (a) A fork in real data}
\end{minipage}\hfill
\begin{minipage}[b]{0.51\columnwidth}
\centering
\includegraphics[width=\linewidth]{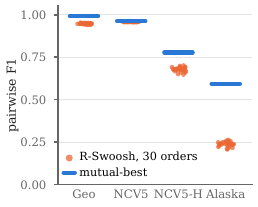}
\par\smallskip{\small\bfseries (b) Accuracy in 30 orders}
\end{minipage}
\caption{(a) A fork among eight records of two places named Paris in four sources (N: New York Times, D: DBpedia, F: Freebase, G: GeoNames). (b) Pairwise F1 of R-Swoosh in 30 processing orders and of mutual-best merging.}
\label{fig:intro}
\end{figure}

\begin{example}\label{ex:paris}
\emph{Consider the Geographic Settlements benchmark~\cite{Saeedi2017ADBIS}, which integrates four duplicate-free sources of place records, DBpedia, Freebase, GeoNames and the New York Times. Records are scored by text similarity discounted by geographic distance (Section~\ref{sec:exp}), and two records match when their score is at least $0.55$, the threshold at which R-Swoosh is most accurate on this benchmark. The DBpedia record ``Paris, Texas'' has no coordinates, so nothing discounts its similarity to records of Paris, France. It matches the GeoNames record of Paris, Texas, and it also matches the GeoNames and Freebase records of Paris, France, with a score of $0.60$ in each case (Figure~\ref{fig:intro}a). An entity can hold only one GeoNames record, so whichever of these comparisons R-Swoosh makes first decides the answer. Over 30 random processing orders, R-Swoosh resolved these eight records in eight different ways, and only 19 of the 30 runs were correct. Merging only pairs in which each record is the other's best partner gives the correct answer in every order, because the best partner of ``Paris, Texas'' is the Freebase record ``paris texas'', with a score of $0.82$.}
\end{example}

The example shows that once source-consistency is enforced, yes/no matching makes the result depend on the order of comparisons, even on a clean benchmark with four sources and a threshold chosen for R-Swoosh itself. The effect is not confined to this example. On every benchmark we use, R-Swoosh returned a different output in each of 30 processing orders, and even its best order was less accurate than mutual-best merging (Figure~\ref{fig:intro}b). Our aim is to answer the following question. \emph{When does ER over duplicate-free sources have a unique answer, and how good is that answer?}

\paragraph{Contributions} We first add sources to the Swoosh model (Section~\ref{sec:model}). The source-aware match keeps Idempotence, Commutativity and Associativity but loses Representativity, and Swoosh's own result, while still unique, stops being a partition of the records. With Boolean matches that satisfy ICAR, the source-consistent resolution is unique if and only if no fork can arise during merging, so forks are the exact obstruction, and an input can have exponentially many resolutions. The best resolution, measured by the total similarity inside entities, can be found in polynomial time for two sources and is NP-hard for three or more~\cite{Bruckner2012ColorfulComponents}.

Next we turn to scored matches (Section~\ref{sec:unique}). Merging only mutual-best pairs gives a unique answer when no scores tie and merging never raises similarity - a condition known as reducibility in hierarchical clustering~\cite{Bruynooghe1977,Murtagh1983} - and this answer equals the output of greedy merging. We propose SC-Swoosh, which computes it with a source-aware nearest-neighbour chain~\cite{Murtagh1983,Mullner2011}. It uses $O(n^2)$ similarity evaluations, never compares two records that the sources rule out, and meets the lower bound exactly on inputs without matches. We then bound the answer's quality (Section~\ref{sec:quality}). With single linkage, greedy merging attains at least $1/K$ of the optimum, which is tight for every $K$. The tight instances also refute the guarantee of $1/2$ claimed for greedy multi-partite matching~\cite{Zhang2015Multipartite} for every three or more sources, and we locate the step where its proof fails. A linear program with lazily added triangle inequalities certifies how close a resolution is to optimal.

Finally, we test the theory on real and semi-synthetic benchmarks with 4 to 26 sources (Section~\ref{sec:exp}). R-Swoosh's output depends on the processing order exactly on the components where forks can occur, while mutual-best merging gives one answer in every order unless ties or non-reducible merges break its conditions. A certified linear-programming bound shows that greedy merging attains at least $0.81$ of the optimum on every dataset, and at least $0.97$ on all but the hardest, far from its worst case of $1/K$. In summary, our contributions are as follows. \emph{(1)} We extend the Swoosh model to $K$ duplicate-free sources and identify the ICAR property that fails. \emph{(2)} We characterise uniqueness, exactly for yes/no matches and through mutual-best merging for scored matches. \emph{(3)} We prove a tight guarantee of $1/K$ for greedy merging, correct a published guarantee, and give the comparison-efficient algorithm SC-Swoosh. \emph{(4)} We empirically validate each prediction of the theory.

Several ingredients come from outside ER, notably the complexity of colourful graph partitioning from bioinformatics~\cite{Bruckner2012ColorfulComponents} and order independence of reciprocal-nearest-neighbour clustering~\cite{Bruynooghe1977,Murtagh1983,Mullner2011}. We restate them in the language of match and merge functions and credit them where they are used. Full proofs appear in the extended version\ifextended~(Appendices~\ref{app:proofs}--\ref{app:quality})\fi.

\section{Preliminaries}
\label{sec:prelim}

In this section we recall the generic ER model of Swoosh~\cite{BenjellounGMSWW09swoosh}, which we extend in Section~\ref{sec:model}, and the notions from hierarchical clustering that we use for scored matches.

\paragraph{Records, matches and merges} Following Swoosh, records are drawn from an infinite domain $\mathcal{R}$, and an \emph{instance} $I\subseteq\mathcal{R}$ is a finite set of input records. A \emph{match function} $\M:\mathcal{R}\times\mathcal{R}\to\{\mathit{true},\mathit{false}\}$ decides whether two records describe the same real-world entity, and a \emph{merge function} $\mergef$ is a partial function from $\mathcal{R}\times\mathcal{R}$ to $\mathcal{R}$, defined exactly on the pairs with $\M(r,s)$, that combines two matching records into one. Both are treated as black boxes. Every record $r$ carries its \emph{base set} $\base(r)\subseteq I$, the input records it was built from, with $\base(r)=\{r\}$ for $r\in I$ and $\base(\mergef(r,s))=\base(r)\cup\base(s)$. Swoosh keeps the same lineage in its proofs and in its union class of match and merge functions~\cite{BenjellounGMSWW09swoosh}. When the base sets of a set of records partition $I$, we call its records \emph{entities} and the set a \emph{partition} of $I$.

\begin{definition}[Merge closure and ER~\cite{BenjellounGMSWW09swoosh}]\label{def:er}
The \emph{merge closure} $\bar I$ of $I$ is the smallest set $S\supseteq I$ such that $\mergef(r,s)\in S$ for all $r,s\in S$ with $\M(r,s)$, and its records are called \emph{derivable}. Let a partial order $\preceq$ on records, called \emph{domination}, be given. A set $I_1$ is dominated by a set $I_2$ if every record of $I_1$ is dominated by some record of $I_2$. The \emph{entity resolution} $ER(I)$ is the set $I'\subseteq\bar I$ such that $\bar I$ is dominated by $I'$ and no strict subset of $I'$ has both properties.
\end{definition}

Swoosh shows that $ER(I)$ exists and is unique for every domination order~\cite[Prop.~2.1]{BenjellounGMSWW09swoosh}. It may be infinite, however, and expensive to compute. Four properties of the match and merge functions make it tractable.

\begin{definition}[ICAR~\cite{BenjellounGMSWW09swoosh}]\label{def:icar}
The functions $\M$ and $\mergef$ satisfy \emph{ICAR} if for all records $r,s,t$,
\begin{itemize}
\item \emph{Idempotence}: $\M(r,r)$ and $\mergef(r,r)=r$,
\item \emph{Commutativity}: $\M(r,s)$ if and only if $\M(s,r)$, and then $\mergef(r,s)=\mergef(s,r)$,
\item \emph{Associativity}: $\mergef(r,\mergef(s,t))=\mergef(\mergef(r,s),t)$ whenever both sides are defined,
\item \emph{Representativity}: if $\mergef(r,s)$ is defined and $\M(r,t)$, then $\M(\mergef(r,s),t)$.
\end{itemize}
\end{definition}

Under ICAR, \emph{merge domination}, in which $r$ is dominated by $s$ when $\M(r,s)$ and $\mergef(r,s)=s$, is a partial order~\cite[Prop.~2.2]{BenjellounGMSWW09swoosh}, and Swoosh uses it as the domination order. Representativity says that a merge never creates evidence against a record that one of its parts matched.

\paragraph{The R-Swoosh algorithm} R-Swoosh~\cite[Alg.~3]{BenjellounGMSWW09swoosh} keeps a set $I'$ of resolved records, initially empty, and a set of unresolved records, initially $I$. It repeatedly removes an unresolved record $r$ and compares it with the records of $I'$ one at a time. At the first $r'\in I'$ with $\M(r,r')$, it removes $r'$ from $I'$ and adds $\mergef(r,r')$ to the unresolved records. If no record of $I'$ matches $r$, it adds $r$ to $I'$. It returns $I'$ when no unresolved record is left. The algorithm leaves open which unresolved record is taken next and in which order $I'$ is scanned, and we call these choices the \emph{processing order}.

\begin{theorem}[Swoosh~\cite{BenjellounGMSWW09swoosh}, Thm.~2.1 and Props.~3.3--3.4]\label{thm:swoosh}
Let $\M$ and $\mergef$ satisfy ICAR, with merge domination. Then $ER(I)$ is finite, and R-Swoosh returns $ER(I)$ under every processing order. On an instance of $n$ records whose resolution has $j$ records, R-Swoosh makes at most $(n-1)^2-(j-1)(j-2)/2$ comparisons, and some such instance forces every algorithm that computes $ER(I)$ to make as many.
\end{theorem}

R-Swoosh discards both records of every merge, so every input record ends up in exactly one returned record. Under ICAR, $ER(I)$ is therefore a partition of $I$ into entities, it is unique, and it is computed in any processing order. Section~\ref{sec:model} shows that the source constraint breaks all three.

\paragraph{Scored matches} Most ER systems decide matches with a score. A \emph{similarity} is a symmetric function $\sigma:\mathcal{R}\times\mathcal{R}\to\mathbb{R}\cup\{-\infty\}$ on records, input or merged, and the match at threshold $\theta$ is $\M(r,s)\Leftrightarrow\sigma(r,s)\ge\theta$. When merges take the union of base sets, a common choice derives $\sigma$ from fixed scores $\omega(x,y)$ between input records by a \emph{linkage}, as in agglomerative hierarchical clustering~\cite{Murtagh1983,Mullner2011}. \emph{Single}, \emph{complete} and \emph{average linkage} set $\sigma(r,t)$ to the maximum, minimum and mean of $\omega(x,y)$ over $x\in\base(r)$ and $y\in\base(t)$.

\begin{definition}[Reducibility~\cite{Bruynooghe1977}]\label{def:reducible}
A similarity $\sigma$ is \emph{reducible} if $\sigma(\mergef(r,s),t)\le\max\bigl(\sigma(r,t),\sigma(s,t)\bigr)$ for all records $r,s,t$ with $\mergef(r,s)$ defined.
\end{definition}

Single, complete and average linkage are reducible, because the score of a merged record with $t$ is the maximum, the minimum or a weighted mean of the scores of its two parts with $t$. Two records are \emph{reciprocal nearest neighbours} in a set if each is the other's most similar record in that set. In hierarchical clustering with scores that depend only on the two clusters compared, reducibility guarantees that merging reciprocal nearest neighbours in any order gives the same result as always merging the globally most similar pair~\cite{Bruynooghe1977,Murtagh1983,Mullner2011}, and the \emph{nearest-neighbour chain} finds such pairs with $O(n^2)$ similarity evaluations~\cite{Murtagh1983,Mullner2011}. Section~\ref{sec:unique} carries both over to duplicate-free sources.

\section{Source-Consistent Entity Resolution}
\label{sec:model}

We now add sources to the Swoosh model. Section~\ref{sec:model-def} defines the model and the answer we seek, and shows which ICAR property the source constraint breaks. Section~\ref{sec:problem} characterises when Boolean matching has a unique answer and shows that the best answer is NP-hard to find. Together they leave open which answer to return when forks exist, and how good it can be. Section~\ref{sec:unique} gives a unique answer for scored matches with an algorithm that computes it, and Section~\ref{sec:quality} bounds its quality. Table~\ref{tab:summary} summarises the results.

\subsection{Sources, Resolutions and Merging}
\label{sec:model-def}
The instance $I$ is the union of $K$ disjoint \emph{sources} $S_1,\dots,S_K$, and $\src(r)$ denotes the source of an input record $r$. Each source is \emph{duplicate-free}, which means that no two of its records describe the same entity. A set of input records is \emph{source-consistent} if no two of its records come from the same source, and a record is source-consistent if its base set is. For a record $r$ we write $\src(r)$ also for the set of sources of $\base(r)$. The one-record-per-source rule is enforced by the \emph{source-aware match}
\[
\MS(r,s) \;\Longleftrightarrow\; \M(r,s) \text{ and } \base(r)\cup\base(s) \text{ is source-consistent.}
\]
We allow merges only under $\MS$, so every derivable record is source-consistent. Two source-consistent records $r$ and $s$ are \emph{compatible} if $\src(r)\cap\src(s)=\emptyset$, that is, if their union is source-consistent.

\begin{example}[The fork]\label{ex:fork}
Let record $a_1$ come from source $A$ and records $b_1$ and $b_2$ from source $B$, and let $\M(a_1,b_1)$ and $\M(a_1,b_2)$ hold. Once $a_1$ and $b_1$ are merged, the merged record cannot also absorb $b_2$, because the entity would then hold two records of $B$, although its part $a_1$ matched $b_2$. Depending on which comparison R-Swoosh makes first, the output is $\{a_1b_1, b_2\}$ or $\{a_1b_2, b_1\}$. In Example~\ref{ex:paris}, the DBpedia record of Paris, Texas plays the role of $a_1$, and the two GeoNames records play $b_1$ and $b_2$.
\end{example}

\begin{proposition}\label{prop:icar}
If $\M$ and $\mergef$ satisfy ICAR, then $\MS$ and $\mergef$ satisfy Idempotence on source-consistent records, Commutativity and Associativity, but in general not Representativity.
\end{proposition}
\begin{proof}[Proof sketch]
The first three properties carry over because the source condition is symmetric and only restricts when merges are allowed. Example~\ref{ex:fork} violates Representativity, since $\MS(a_1,b_2)$ holds while $\MS(\mergef(a_1,b_1),b_2)$ does not.\fullproof{app:model}
\end{proof}

Without Representativity, Theorem~\ref{thm:swoosh} no longer applies. With domination by inclusion of base sets, $ER(I)$ still exists and is unique, but it stops being a partition. In Example~\ref{ex:fork} it is $\{a_1b_1,a_1b_2\}$, which places $a_1$ in two entities\ifextended~(Proposition~\ref{prop:erI})\fi. Applications need a partition, so we define the answer directly.

\begin{table}[t]
\caption{Summary of results. $n$: input records, $n_k$: records of source $k$, $K$: sources.}
\label{tab:summary}
\footnotesize\setlength{\tabcolsep}{3pt}
\begin{tabular}{@{}>{\raggedright\arraybackslash}p{2.0cm}>{\raggedright\arraybackslash}p{4.5cm}l@{}}
\toprule
Setting & Result & Where \\
\midrule
Boolean, ICAR & unique $\Leftrightarrow$ no reachable fork & Thm.~\ref{thm:fork} \\
 & $2^{n/3}$ resolutions on some inputs & Prop.~\ref{prop:rswoosh} \\
Scored, reducible, no ties & mutual-best merging is unique and equals greedy merging & Thm.~\ref{thm:mutualbest} \\
 & SC-Swoosh: at most $(4n-2)(n-1)$ evaluations, none on incompatible pairs & Thm.~\ref{thm:algo} \\
 & every exact algorithm: $\sum_{k<l}n_kn_l$ on some input & Prop.~\ref{prop:lower} \\
Optimum $\OPT$ & polynomial for $K=2$, NP-hard for $K\ge 3$ & Prop.~\ref{prop:hard} \\
Greedy merging & $\W\ge\OPT/K$ and $\W\ge\mathrm{LP}/K$, tight for every $K$ & Thm.~\ref{thm:greedy} \\
 & published bound $1/2$ false for $K\ge 3$ & Prop.~\ref{prop:sixrecords} \\
Real data & certified lower bound on $\W/\OPT$ & Prop.~\ref{prop:lpbound} \\
\bottomrule
\end{tabular}
\end{table}

\begin{definition}[Source-consistent resolution]\label{def:scr}
A set $P$ of records is a \emph{source-consistent resolution} of $I$ if (i) the base sets of the records in $P$ partition $I$, (ii) every record in $P$ is derivable from $I$ using $\MS$ and $\mergef$, with each input record used once, and (iii) no two records of $P$ match under $\MS$. We write $\SCR(I)$ for the set of all such resolutions.
\end{definition}

To reason about the order of merges, we view ER as a rewriting process. A \emph{state} is a set of records whose base sets partition $I$, and the initial state is $I$. A \emph{step} $X\to X'$ replaces two records $r,s$ of the state $X$ with $\MS(r,s)$ by $\mergef(r,s)$. A state with no possible step is a \emph{normal form}, and we write $X\to^*X'$ when $X'$ is reachable from $X$ by steps.

\begin{lemma}\label{lem:normal}
The normal forms reachable from $I$ are exactly the source-consistent resolutions of $I$.
\end{lemma}

\begin{proposition}\label{prop:rswoosh}
(i) Every run of R-Swoosh with $\MS$, under any processing order, is a sequence of steps that ends in a member of $\SCR(I)$. (ii) For every $m\ge 1$ some instance with $3m$ records has $2^m$ source-consistent resolutions.
\end{proposition}

\subsection{Uniqueness and Optimal Resolutions}
\label{sec:problem}
\begin{definition}[Fork]\label{def:fork}
A state contains a \emph{fork} if it has records $r,s,t$ with $\MS(r,s)$ and $\MS(r,t)$ such that $\base(r)\cup\base(s)\cup\base(t)$ is not source-consistent.
\end{definition}

\begin{theorem}\label{thm:fork}
Let $\M$ and $\mergef$ satisfy ICAR. Then $|\SCR(I)|=1$ if and only if no state reachable from $I$ contains a fork. In that case R-Swoosh run with $\MS$ returns the unique resolution under every processing order.
\end{theorem}
\begin{proof}[Proof sketch]
Merging always stops, so by Newman's lemma~\cite{Newman1942} it is enough that two different steps from a reachable state can be completed to a common state. Steps on disjoint pairs commute. For two steps that share a record, merging $r$ with $s$ or with $t$, the absence of a fork makes $\base(r)\cup\base(s)\cup\base(t)$ source-consistent, Representativity of $\M$ gives $\MS(\mergef(r,s),t)$ and $\MS(\mergef(r,t),s)$, and Commutativity with Associativity make the two results equal. Conversely, if a reachable state has a fork $r,s,t$, merging $r$ with $s$ and merging $r$ with $t$ lead to resolutions that place $r$ with $s$ and with $t$ respectively, and these differ because $r$, $s$ and $t$ cannot share an entity.\fullproof{app:model}
\end{proof}

A sufficient condition needs only one run of R-Swoosh.

\begin{corollary}\label{cor:nobind}
Let $\M$ and $\mergef$ satisfy ICAR. If Swoosh's result $ER(I)$, computed with $\M$ and ignoring sources, has only source-consistent records, then $\SCR(I)=\{ER(I)\}$, and R-Swoosh with $\MS$ makes the same comparisons as R-Swoosh with $\M$ under every processing order.
\end{corollary}

The condition is not necessary\ifextended~(Example~\ref{ex:converse})\fi, since a merged record may match a record that neither of its parts matched.

So with Boolean matches the answer is unique when no fork can arise and depends on the order of merges otherwise, with exponentially many answers on some inputs (Proposition~\ref{prop:rswoosh}). Section~\ref{sec:exp} shows that forks are common on real data.

\paragraph{Optimal resolutions} Since the resolution need not be unique, we also ask how good one is. Let $w(x,y)\ge 0$ be a weight on pairs of input records, with $w(x,y)=0$ when $x$ and $y$ come from the same source. In our experiments $w(x,y)$ is the similarity of $x$ and $y$ when it is at least $\theta$, and $0$ otherwise.

\begin{definition}[Total similarity]\label{def:opt}
The \emph{total similarity} of a partition $P$ of $I$ is
\[
\W(P)\;=\;\sum_{p\in P}\ \sum_{\{x,y\}\subseteq\base(p)} w(x,y),
\]
and $\OPT$ is the largest $\W(P)$ over all partitions of $I$ into source-consistent entities.
\end{definition}

This is the objective of multi-partite entity matching~\cite{Zhang2015Multipartite}. Every resolution is such a partition, so a lower bound against $\OPT$ also holds against the best resolution.

\begin{proposition}[from~\cite{Bruckner2012ColorfulComponents}]\label{prop:hard}
Computing $\OPT$ is solvable in polynomial time for $K=2$ and NP-hard for every $K\ge 3$, already with weights in $\{0,1\}$. The hardness holds also when $\OPT$ is taken over source-consistent resolutions.
\end{proposition}

So for inputs with forks there is no canonical answer, and the best one is hard to find. The next two sections close this gap.

\section{Mutual-Best Merging and the SC-Swoosh Algorithm}
\label{sec:unique}

Forks make Boolean matching order dependent because a record cannot choose between two matches. Scores let it choose. This section shows that merging only mutual-best pairs gives a unique answer under reducibility, and gives an algorithm that computes it with few similarity evaluations.

\subsection{Mutual-Best Merging}
We now match by a similarity $\sigma$ at threshold $\theta$ (Section~\ref{sec:prelim}) and merge with a commutative $\mergef$. The \emph{source-aware score} $\sigma^S(r,s)$ equals $\sigma(r,s)$ when $r$ and $s$ are compatible and $-\infty$ otherwise, so that $\MS(r,s)$ holds exactly when $\sigma^S(r,s)\ge\theta$. The similarity has \emph{no ties} if no record of a reachable state has two partners with the same score $\sigma^S\ge\theta$.

\begin{definition}[Mutual best]\label{def:mutualbest}
Two records of a state are \emph{mutual best} if each has the highest $\sigma^S$ with the other among the records of the state. A \emph{mutual-best step} merges a mutual-best pair $r,s$ with $\sigma^S(r,s)\ge\theta$.
\end{definition}

Mutual-best pairs are the reciprocal nearest neighbours of Section~\ref{sec:prelim} under the source-aware score. The classical argument carries over to sources through two lemmas.

\begin{lemma}\label{lem:reducS}
If $\sigma$ is reducible, then so is $\sigma^S$.
\end{lemma}

\begin{lemma}\label{lem:stay}
Assume $\sigma$ is reducible and has no ties. If $r,s$ are mutual best in a reachable state with $\sigma^S(r,s)\ge\theta$, they are still mutual best, with the same score, after any other such pair $u,v$ is merged.
\end{lemma}

\begin{algorithm}[t]
\caption{Mutual-best merging}\label{alg:mb}
\begin{algorithmic}[1]
\Require input records $I$, similarity $\sigma$, merge $\mergef$, threshold $\theta$
\State $P \gets I$
\While{some pair $r,s\in P$ has $\sigma^S(r,s)\ge\theta$}
  \State choose a mutual-best pair $r,s\in P$ with $\sigma^S(r,s)\ge\theta$
  \State $P \gets P\setminus\{r,s\}\cup\{\mergef(r,s)\}$
\EndWhile
\State \Return $P$
\end{algorithmic}
\end{algorithm}

Algorithm~\ref{alg:mb} performs mutual-best steps until no pair scores $\theta$ or more. A mutual-best pair exists while some pair does, because the pair with the highest score is mutual best. Line~3 leaves the choice of pair open, and \emph{greedy merging} always merges the pair with the highest score.

\begin{proposition}\label{prop:greedytime}
Let $\sigma$ be single linkage over scores $\omega$ on a set $H$ of candidate pairs. Greedy merging scans $H$ by non-increasing score and merges the entities of a pair with $\omega\ge\theta$ exactly when they are different and compatible. It is therefore the greedy multi-partite matching of Zhang et al.~\cite{Zhang2015Multipartite}, and it runs in $O(|H|(\log|H|+K))$ time.
\end{proposition}

\begin{theorem}\label{thm:mutualbest}
If $\sigma$ is reducible and has no ties, every run of Algorithm~\ref{alg:mb} returns the same source-consistent resolution, whatever mutual-best pair it chooses at each step, and this resolution is the output of greedy merging.
\end{theorem}
\begin{proof}[Proof sketch]
Every run stops, and by Lemma~\ref{lem:stay} two different mutual-best steps from one state commute. By Newman's lemma~\cite{Newman1942} all runs end in one state, which has no pair with $\sigma^S\ge\theta$ and is therefore a resolution (Lemma~\ref{lem:normal}). Greedy merging is one of the runs.
\end{proof}

Theorem~\ref{thm:mutualbest} is the source-aware counterpart of order independence for reciprocal-nearest-neighbour clustering~\cite{Murtagh1983,Mullner2011,Sumengen2021}, and for $K=2$ with single linkage it is the order independence of locally dominant matching~\cite{Preis1999,Hoepman2004}. What is new is Lemma~\ref{lem:reducS}, which says that the hard source constraint preserves reducibility. Both conditions are needed. With tied scores the fork of Example~\ref{ex:fork} has two mutual-best runs, and a merge that raises similarity can create a new best partner and make the result depend on the order\ifextended~(Examples~\ref{ex:ties} and~\ref{ex:nonreducible})\fi. Section~\ref{sec:exp} meets both cases on real data.

\subsection{The SC-Swoosh Algorithm}
\label{sec:algo}
By Theorem~\ref{thm:mutualbest} an algorithm only needs to find mutual-best pairs cheaply. SC-Swoosh (Algorithm~\ref{alg:scswoosh}) does this with the nearest-neighbour chain of hierarchical clustering~\cite{Murtagh1983,Mullner2011}, adapted to generic ER. It never computes the similarity of incompatible records, and it \emph{retires} a record with no partner at or above $\theta$ as a final entity (line~7). The similarity is a black box, and cost is measured in similarity evaluations, the counterpart of Swoosh's comparisons. The \emph{best partner} of an active record $x$ is the compatible active record $y$ with the highest $\sigma(x,y)$ among those with $\sigma(x,y)\ge\theta$.

\begin{algorithm}[t]
\caption{SC-Swoosh}\label{alg:scswoosh}
\begin{algorithmic}[1]
\Require input records $I$, similarity $\sigma$, merge $\mergef$, threshold $\theta$
\State $A \gets I$ \Comment{active records}; $C \gets$ empty stack \Comment{chain}
\While{$A \neq \emptyset$}
  \If{$C$ is empty} push any $r\in A$ onto $C$ \EndIf
  \State $x \gets$ top of $C$
  \State $y \gets \arg\max\{\sigma(x,z) : z\in A\setminus\{x\},\ \src(x)\cap\src(z)=\emptyset,\ \sigma(x,z)\ge\theta\}$
  \If{no such $y$} pop $x$, remove it from $A$ and output it
  \ElsIf{$y$ is just below $x$ on $C$} pop $x$ and $y$; $A \gets A\setminus\{x,y\}\cup\{\mergef(x,y)\}$
  \Else{} push $y$ onto $C$
  \EndIf
\EndWhile
\end{algorithmic}
\end{algorithm}

\begin{lemma}[Chain invariant]\label{lem:chain}
Let $\sigma$ be reducible with no ties, and write the chain as $c_1,\dots,c_h$ from bottom to top. At the start of every iteration of Algorithm~\ref{alg:scswoosh}, every $c_i$ is active, $c_{i+1}$ is the best partner of $c_i$ for every $i<h$, and $\theta\le\sigma(c_1,c_2)<\dots<\sigma(c_{h-1},c_h)$. A record is retired only when it is alone on the chain, and a retired record scores below $\theta$ under $\sigma^S$ with every record that exists at any later time.
\end{lemma}

\begin{theorem}\label{thm:algo}
Let $\sigma$ be reducible with no ties. On $n$ input records, SC-Swoosh returns the resolution of Theorem~\ref{thm:mutualbest}, calls $\sigma$ at most $(4n-2)(n-1)$ times, and never calls $\sigma$ on two incompatible records. In particular, an entity that covers all $K$ sources is retired without further evaluations.
\end{theorem}
\begin{proof}[Proof sketch]
By Lemma~\ref{lem:chain}, every merge joins two records that are each other's best partner, and retired records score below $\theta$ with all later records, so the run is a run of Algorithm~\ref{alg:mb}. Each iteration makes one query of at most $n-1$ evaluations and ends in one of at most $n$ retirements, $n-1$ merges or $2n-1$ pushes.
\end{proof}

\begin{proposition}\label{prop:lower}
Consider deterministic algorithms that see records only through their sources, $\sigma$ and $\mergef$, and merge only pairs that they have seen to reach $\theta$. Every such algorithm that always returns the correct resolution makes at least $\sum_{k<l} n_k n_l$ similarity evaluations on some input with source sizes $n_1,\dots,n_K$. SC-Swoosh makes exactly this many on every input in which no pair reaches $\theta$.
\end{proposition}

In practice $\sigma$ is computed only for candidate pairs produced by blocking~\cite{Papadakis2021Blocking}, and the guarantees carry over.

\begin{proposition}\label{prop:blocking}
Let $H$ be a set of candidate pairs with scores $\omega:H\to[0,1]$, extend $\omega$ by $0$ to all other pairs, let $\theta>0$, and let $\sigma$ be single, complete or average linkage over $\omega$. Then $\sigma$ is reducible, and $\sigma(r,t)=0$ unless some pair of $H$ joins $\base(r)$ and $\base(t)$. So Theorem~\ref{thm:algo} applies when there are no ties, and SC-Swoosh may skip every active record that contains no candidate partner of a record of $x$ without changing its output.
\end{proposition}

Compared with R-Swoosh (Theorem~\ref{thm:swoosh}), SC-Swoosh gives up a constant factor in the worst case in exchange for an answer that does not depend on the processing order.

\section{Approximation Guarantees}
\label{sec:quality}

Theorem~\ref{thm:mutualbest} makes the answer unique, while Proposition~\ref{prop:hard} makes the best answer hard to find. This section shows that greedy merging attains at least $1/K$ of $\OPT$, that this is tight, and that a published guarantee of $1/2$ is false, and it gives an algorithm that certifies quality on a given instance. Greedy merging uses single linkage over $w$ (Proposition~\ref{prop:greedytime}), and every positive weight is at least $\theta$. Its accepted pairs form a forest $F$ with one spanning tree per output entity, and its output $G$ satisfies $\W(G)\ge w(F)$.

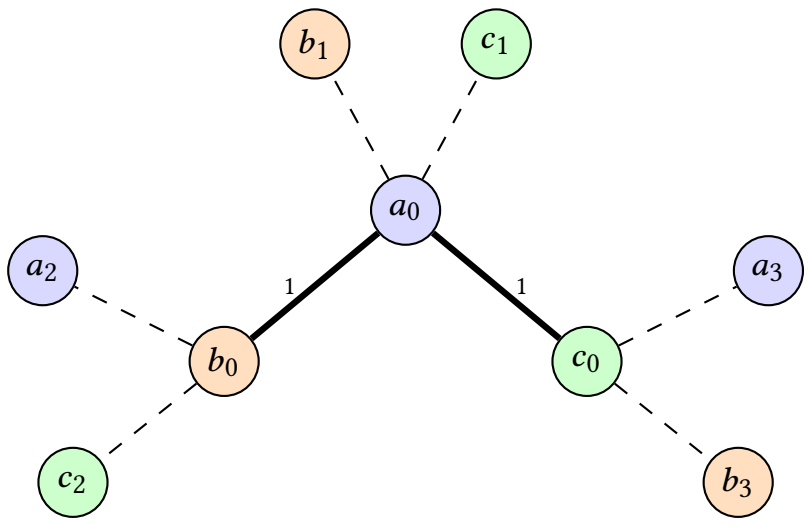
\begin{figure}[t]
\centering
\begin{tikzpicture}[
  rec/.style={circle,draw,inner sep=1pt,minimum size=13pt,font=\scriptsize},
  A/.style={rec,fill=blue!15}, B/.style={rec,fill=orange!25}, C/.style={rec,fill=green!20},
  g/.style={very thick}, o/.style={dashed}]
  \node[A] (a0) at (0,0) {$a_0$};
  \node[B] (b0) at (-1.2,-1.0) {$b_0$};
  \node[C] (c0) at (1.2,-1.0) {$c_0$};
  \draw[g] (a0) -- node[left,font=\tiny]{1} (b0);
  \draw[g] (a0) -- node[right,font=\tiny]{1} (c0);
  \node[B] (b1) at (-0.6,1.1) {$b_1$}; \node[C] (c1) at (0.6,1.1) {$c_1$};
  \draw[o] (a0) -- (b1); \draw[o] (a0) -- (c1);
  \node[A] (a2) at (-2.4,-0.4) {$a_2$}; \node[C] (c2) at (-2.2,-1.8) {$c_2$};
  \draw[o] (b0) -- (a2); \draw[o] (b0) -- (c2);
  \node[A] (a3) at (2.4,-0.4) {$a_3$}; \node[B] (b3) at (2.2,-1.8) {$b_3$};
  \draw[o] (c0) -- (a3); \draw[o] (c0) -- (b3);
\end{tikzpicture}
\caption{The star of stars for $K=3$ (colours are sources). Solid pairs have weight $1$, dashed pairs $1-\epsilon$ and all others $0$. Greedy forms $\{a_0,b_0,c_0\}$ with $\W=2$, while the optimum takes the three dashed stars with $\W\approx 6$.}
\label{fig:stars}
\end{figure}

\subsection{The Pairwise Relaxation}
Zhang, Rubinstein and Gemmell~\cite{Zhang2015Multipartite} relax $\OPT$ to a linear program that keeps only the one-to-one constraint between each pair of sources. With a variable $\delta_{xy}$ for every pair of records from different sources, it reads
\begin{align*}
\mathrm{LP}=\max\ & \textstyle\sum_{x,y} w(x,y)\,\delta_{xy}\\
\text{s.t.}\ & \textstyle\sum_{y\in S_k}\delta_{xy}\le 1 \quad\text{for each } x \text{ and } k\neq\src(x),\\
& \delta\ge 0,
\end{align*}
and its dual has a variable $\lambda_{x,k}\ge 0$ for each record $x$ and source $k\neq\src(x)$,
\begin{align*}
\min\ & \textstyle\sum_{x}\sum_{k\neq\src(x)} \lambda_{x,k}\\
\text{s.t.}\ & \lambda_{x,\src(y)}+\lambda_{y,\src(x)}\ge w(x,y) \quad\text{for each pair } x,y.
\end{align*}

\begin{proposition}\label{prop:lprelax}
For every instance $\OPT\le\mathrm{LP}$, with equality when $K=2$. For $K\ge 3$ the inequality can be strict.
\end{proposition}

\begin{example}[Pairwise constraints do not give a partition]\label{ex:remark}
The pairs $a_1b_1$, $b_1c_1$ and $c_1a_2$ give each record at most one partner in each other source, but their transitive closure joins $a_1$ and $a_2$, which share source $A$. With weight $1$ on these pairs and $0$ elsewhere, $\mathrm{LP}=3$ while $\OPT=2$. This refutes Remark~3.5 of the published version of~\cite{Zhang2015Multipartite}, which states that the problem ``guarantees transitivity'' because the closure of a feasible matching would only add weight.
\end{example}

\subsection{A Tight Guarantee for Greedy Merging}

The proof rests on a counting lemma about forests that cannot be extended.

\begin{definition}[Maximal source-consistent forest]\label{def:forest}
Let $H$ be a set of pairs of records from different sources. A set $F\subseteq H$ is a \emph{source-consistent forest} for $H$ if it has no cycle and the records of each of its trees are source-consistent. It is \emph{maximal} if every pair of $H$ joins two records of one tree, or two trees that are not compatible. Records that no pair of $F$ touches form one-record trees.
\end{definition}

\begin{lemma}[Counting]\label{lem:countfrac}\label{lem:count}
Let $F$ be a maximal source-consistent forest for $H$, and let $\delta$ be a feasible solution of $\mathrm{LP}$ with $\delta_e=0$ for every pair $e\notin H$. Then $\sum_e\delta_e\le K\,|F|$. In particular, every set of pairs of $H$ that lie inside the entities of one source-consistent partition has at most $K|F|$ pairs.
\end{lemma}
\begin{proof}
We distribute the value $\delta_e$ of every pair over the trees of $F$ and show that a tree with $s$ records receives at most $K(s-1)$, which is $K$ times its number of pairs. No pair of $H$ joins two one-record trees, because those would be compatible, contradicting maximality. A pair inside one tree, or between two trees with at least two records each, gives $\delta_e/2$ to each endpoint. A pair between a tree $T$ with at least two records and a one-record tree $\{y\}$ gives all of $\delta_e$ to its endpoint in $T$.

Let $x$ lie in a tree $T$ with $s\ge 2$ records. The constraints of $\mathrm{LP}$ for $x$ give $\sum_y\delta_{xy}\le K-1$, one unit for each other source. Let $a$ be the total value of the pairs from $x$ to one-record trees $\{y\}$. By maximality $T$ and $\{y\}$ are incompatible, so $\src(y)$ is one of the $s-1$ sources of $T$ other than $\src(x)$, and the constraints for $x$ and those sources give $a\le s-1$. Record $x$ therefore receives at most $a+(K-1-a)/2=(K-1+a)/2\le(K+s-2)/2$, and $T$ at most $s(K+s-2)/2$. This is at most $K(s-1)$, because the difference is $(s-2)(s-K)/2\le 0$ for $2\le s\le K$. Summing over the trees gives $\sum_e\delta_e\le K\sum_T(s_T-1)=K|F|$. The last claim takes $\delta$ to be the indicator vector of the set.
\end{proof}

\begin{theorem}\label{thm:greedy}
On every instance with $K$ duplicate-free sources, greedy merging with single linkage over $w$ returns a resolution $G$ with $\W(G)\ge\mathrm{LP}/K\ge\OPT/K$. The factor $1/K$ is tight for every $K\ge 2$, against both $\OPT$ and $\mathrm{LP}$.
\end{theorem}
\begin{proof}[Proof]
For $\tau>0$ let $H_\tau$ be the pairs with weight at least $\tau$ and $F_\tau$ the pairs that greedy accepted with weight at least $\tau$. Greedy scans all of $H_\tau$ before any lighter pair, and a pair that it rejects joins one tree or two incompatible trees, which stays so because trees only grow. So $F_\tau$ is a maximal source-consistent forest for $H_\tau$. Let $\delta$ be an optimal solution of $\mathrm{LP}$. Its restriction to $H_\tau$ is feasible, so Lemma~\ref{lem:countfrac} gives $\sum_{e\in H_\tau}\delta_e\le K|F_\tau|$. Writing each weight as an integral over thresholds,
\[
\mathrm{LP}=\int_0^\infty\textstyle\sum_{e\in H_\tau}\delta_e\,d\tau\;\le\;K\int_0^\infty|F_\tau|\,d\tau\;=\;K\,w(F)\;\le\;K\,\W(G).
\]
Tightness follows from Proposition~\ref{prop:stars}.\fullproof{app:quality}
\end{proof}

\begin{proposition}[The star of stars]\label{prop:stars}
For every $K\ge 2$ and $0<\epsilon\le 1/2$ there is an instance with $K$ records in each of $K$ sources on which greedy merging attains $\W(G)=K-1$ while $\OPT=\mathrm{LP}=K(K-1)(1-\epsilon)$, so that $\W(G)/\OPT=1/(K(1-\epsilon))$.
\end{proposition}

A centre $a_0$ is joined with weight $1$ to one record of every other source, and each of these $K$ records has $K-1$ further partners of weight $1-\epsilon$ (Figure~\ref{fig:stars}). Greedy first builds an entity that covers all sources and must then reject every other pair, while the optimum takes the $K$ stars.

\subsection{The Published Guarantee of One Half}
\label{sec:zhang}
Zhang, Rubinstein and Gemmell state that greedy multi-partite matching attains at least half of the maximum weight on every $m$-partite graph~\cite[Thm.~4.2]{Zhang2015Multipartite}, proved against $\mathrm{LP}$. By Propositions~\ref{prop:greedytime} and~\ref{prop:stars} the ratio can approach $1/3$ for $m=3$. The smallest counterexample we found has six records.

\begin{proposition}\label{prop:sixrecords}
Let sources $A$, $B$ and $C$ hold records $a_1,a_2$, $b_1,b_2$ and $c_1,c_2$, with $w(a_1,b_1)=w(a_1,c_1)=1$, $w(a_1,b_2)=w(a_2,b_1)=w(b_1,c_2)=w(b_2,c_1)=1-\epsilon$ for some $0<\epsilon<1/2$, and weight $0$ on all other pairs. Then greedy merging attains $\W(G)=2$ while $\OPT=\mathrm{LP}=5-4\epsilon$, a ratio that tends to $2/5$. Adding sources with no records gives the same ratio for every $m\ge 3$.
\end{proposition}

Greedy forms $\{a_1,b_1,c_1\}$ and must reject the four other pairs, while $\{a_1,b_2,c_1\},\{a_2,b_1,c_2\}$ holds five. For $m=2$ greedy is the classical greedy bipartite matching, and the published guarantee holds.

\paragraph{Where the published proof fails} The proof builds a dual solution in which a record has positive value only on the constraints for the sources of its greedy partners. In Proposition~\ref{prop:sixrecords}, the pair $b_2c_1$ needs $\lambda_{b_2,C}+\lambda_{c_1,B}\ge 1-\epsilon$, but $b_2$ has no greedy partner and the only greedy partner of $c_1$ is $a_1$, from source $A$. Both values are $0$, and the dual is infeasible. In general, greedy rejects a pair because the two entities clash on a third source, so the dual value sits on a different pair of sources from the one that needs it. With $m=2$ there is only one pair of sources. Placing each record's value on all its $K-1$ constraints repairs the proof, but only gives $1/(2(K-1))$\ifextended~(Proposition~\ref{prop:repaired})\fi, because each value is paid $K-1$ times. Lemma~\ref{lem:countfrac} avoids this cost by charging pairs to trees instead of records.

\subsection{Certifying Quality on Real Data}
To measure $\W/\OPT$ on a given instance we need an upper bound close to $\OPT$. $\mathrm{LP}$ is too weak (Example~\ref{ex:remark}), so Algorithm~\ref{alg:lpbound} adds the triangle inequalities $x_{ab}+x_{bc}-x_{ac}\le 1$ of correlation clustering, lazily. A \emph{violated wedge} is a triple $(a,b,c)$ with $ab,bc\in X$, $\src(a)\ne\src(c)$ and $x_{ab}+x_{bc}-x_{ac}>1$, where $x_{ac}=0$ if $ac\notin X$. It works on one connected component of positive-weight pairs at a time, which loses nothing.

\begin{algorithm}[t]
\caption{Certified upper bound on $\OPT$}\label{alg:lpbound}
\begin{algorithmic}[1]
\Require component records $V$, weights $w>0$ on pairs $E\subseteq V\times V$, rounds $R$
\State $X\gets E$; $T\gets\emptyset$ \Comment{variables and triangle cuts}
\For{$\rho=1,\dots,R$}
  \State $(U,x)\gets$ optimum of $\max\sum_{e\in X}w(e)x_e$ subject to the source constraints of $\mathrm{LP}$ on $X$, the cuts in $T$ and $0\le x\le 1$
  \State $Q\gets$ the violated wedges $(a,b,c)$ of $x$
  \If{$Q=\emptyset$} \Return $U$ \EndIf
  \State add every missing pair $ac$ of $Q$ to $X$ with weight $0$, and the cuts of $Q$ to $T$
\EndFor
\State \Return $U$
\end{algorithmic}
\end{algorithm}

\begin{proposition}\label{prop:lpbound}
Every value $U$ computed by Algorithm~\ref{alg:lpbound} satisfies $U\ge\OPT$ for the component. Without cuts, $U$ equals $\mathrm{LP}$ restricted to the component. If it stops with an integral $x$ and no violated wedge, then $U=\OPT$, and the pairs with $x_e=1$ are the pairs inside the entities of an optimal partition.
\end{proposition}

Divided into the $\W$ of any resolution, the bound gives a certified lower bound on $\W/\OPT$. On the components of our data where $\OPT$ is known, it equals $\OPT$ on 99.9\% of them (Section~\ref{sec:rq3}).

\section{Experiments}
\label{sec:exp}
In this section we test the predictions of Sections~\ref{sec:model}--\ref{sec:quality} on real and semi-synthetic data. In particular, we study the following questions.
\begin{itemize}
\item[(1)] Section~\ref{sec:exp-order}: Do standard multi-source ER methods depend on the processing order, do forks account for it, as Theorem~\ref{thm:fork} predicts, and what causes forks in real data?
\item[(2)] Section~\ref{sec:exp-unique}: Does mutual-best merging give one answer in every order, and does order dependence return when the conditions of Theorem~\ref{thm:mutualbest} fail?
\item[(3)] Section~\ref{sec:rq3}: How close does greedy merging come to $\OPT$ on real data and on planted worst cases, and how accurate is it against the ground truth at every threshold?
\item[(4)] Section~\ref{sec:exp-cost}: How many similarity evaluations does SC-Swoosh need as the numbers of records and sources grow?
\end{itemize}

\paragraph{Summary of findings} First, R-Swoosh with the source-aware match returned a different output in each of 30 processing orders on every dataset, and its runs disagreed on exactly the components where a fork is possible. At forks where the scores favour the true match, greedy found that match in 91\% of cases and R-Swoosh in 36\%. Second, mutual-best merging with linkage similarities gave one output in every order except where scores are tied, while a common merge function that violates reducibility brought order dependence back. Third, greedy merging attained at least $0.97$ of $\OPT$ on all datasets except Alaska and at least $0.81$ there, while its worst case of $1/K$ appeared only on planted instances and disappeared under noise. Mutual-best merging was at least as accurate as the order-dependent baselines at every threshold. Fourth, SC-Swoosh made 1.8 to 2.6 times as many evaluations as blocked R-Swoosh on NC Voters with five sources, and up to 15.5 times as many on synthetic data with 20.

\subsection{Setup}
\label{sec:setup}

\subsubsection{Environment} We implemented all methods in Python~3.9 with NumPy~2.0 and SciPy~1.13, whose HiGHS solver~\cite{HuangfuHall2018HiGHS} solves our linear and integer programs, and computed embeddings with sentence-transformers~5.1~\cite{ReimersGurevych2019SBERT}. Every run used one core of an Apple M3 Pro laptop with 36\,GB of memory. Code, data preparation and all raw results are in the artifact.

\subsubsection{Datasets} Table~\ref{tab:data} lists the datasets. All sources are duplicate-free, and ground truth is known for every record.
\begin{itemize}
\item \emph{Geographic Settlements}~\cite{Saeedi2017ADBIS}: 3,054 place records from DBpedia, Freebase, GeoNames and the New York Times, each a place name with coordinates where available.
\item \emph{North Carolina Voters}~\cite{Saeedi2017ADBIS}: voter records with given name, surname, suburb and postcode, split into 5 and into 10 sources. We sample 2,000 entities from each.
\item \emph{Alaska}~\cite{Crescenzi2021Alaska}: product pages from 24 camera and 26 monitor websites. A record is a page title followed by its attribute values of fewer than 60 characters, truncated to 300 characters. The websites contain duplicates, so we keep one labelled record, chosen at random, per website and entity.
\item \emph{Hardened} (suffix -H): Geographic and NC Voters 5 with harder noise. Each source draws a corruption level uniformly from $[0.2,0.6]$, and every record of the source receives typos, token drops, abbreviations and token swaps with probabilities proportional to that level. In addition, 30\% of the entities get a \emph{sibling}, a new entity whose text differs from the entity's longest text in one digit or one qualifier word. The sibling has a corrupted record in a random 80\% of the entity's sources and, on Geographic, coordinates moved 22 to 78\,km north or south. Siblings are distinct entities, so the sources stay duplicate-free, and they are what creates forks.
\item \emph{Synthetic}: $K=5$ sources built from 400 publication records of the DBLP side of the DBLP--ACM benchmark. Each entity appears in each source with probability $0.6$, at most once and in at least one source, and each source has its own corruption level in $[0.2,0.6]$. A fraction $\rho\in\{0,0.1,0.2,0.4\}$ of the entities get a sibling that differs in its year or in one word. For the cost experiment we vary $K\in\{3,5,10,15,20\}$ with 600 entities and $\rho=0.2$.
\end{itemize}

\begin{table}[t]
\caption{Datasets. Multi: entities with two or more records. Pairs: candidate pairs after blocking. $\theta^*$: greedy's best threshold. $k$-F1: greedy's $k$-tuple F1 at $\theta^*$, a measure of difficulty.}
\label{tab:data}
\footnotesize\setlength{\tabcolsep}{3.2pt}
\input{tables/datasets}
\end{table}

\begin{figure*}[t]
\centering
\includegraphics[width=\textwidth]{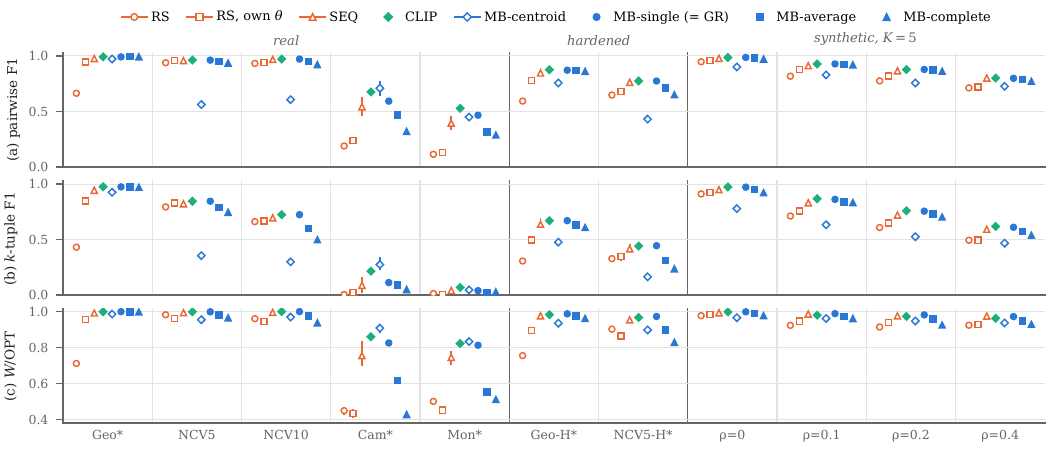}
\caption{All methods on all datasets at $\theta^*$: (a) pairwise F1, (b) $k$-tuple F1 and (c) $\W/\OPT$. Orange marks the order-dependent baselines, green CLIP, and blue mutual-best merging. Open markers are methods whose output depends on the processing order. The marker is the mean over 30 random orders and the vertical line runs from the worst order to the best. Filled markers are deterministic or gave one output in all 30 orders, except MB-single on Geo-H, which gave two because of tied scores (Section~\ref{sec:exp-unique}). MB-single and GR differ only in tie-breaking, by at most $0.006$ in F1. On datasets marked $\ast$ some components are bounded by Algorithm~\ref{alg:lpbound}, so (c) shows certified lower bounds. ``RS, own $\theta$'' runs R-Swoosh at its own best threshold, and its $\W$ is measured at $\theta^*$. Cam and Mon are the Alaska verticals, and $\rho$ is the sibling rate of the synthetic data. \ifextended Table~\ref{tab:dense} in Appendix~\ref{app:exp} gives the exact values.\else The extended version gives the exact values.\fi}
\label{fig:dense}
\end{figure*}

\subsubsection{Similarity, blocking and merges} Each record is the concatenation of its attribute values, with a unit-norm embedding $e_x$ from all-MiniLM-L6-v2. The score of two records from different sources is
\[
\omega(x,y)\;=\;\tfrac12\bigl(\max(0,\langle e_x,e_y\rangle)+J_3(x,y)\bigr)\cdot\gamma(x,y),
\]
where $J_3$ is the Jaccard similarity of the sets of character 3-grams, and $\gamma(x,y)=e^{-d(x,y)/100\,\mathrm{km}}$ for the great-circle distance $d$ when both records have coordinates, and $1$ otherwise. Blocking keeps the set $H$ of pairs in which one record is among the 10 nearest embedding neighbours of the other in other sources, and all other pairs score $0$. Merges take the union of base sets, and $\sigma$ is single, average or complete linkage over $\omega$, which is reducible (Proposition~\ref{prop:blocking}). To test reducibility we also use two consolidating merges that are common in practice. The \emph{centroid} merge represents a merged record by the normalised mean embedding of its base records and scores it by cosine, and the \emph{concatenation} merge joins the texts and scores them by $J_3$.

\subsubsection{Methods} We compare three groups.
\begin{itemize}
\item \emph{Order-dependent baselines.} RS is R-Swoosh with the source-aware match, where $\M$ is the union-class match of Swoosh, true when some pair of input records scores at least $\theta$. It satisfies ICAR~\cite[Prop.~2.4]{BenjellounGMSWW09swoosh}, so Theorem~\ref{thm:fork} applies. SEQ adds one source at a time in a random order and assigns its records to the current entities by a maximum-weight bipartite assignment over single-linkage scores of at least $\theta$~\cite{Vatsalan2020Incremental,Zhang2015Multipartite}.
\item \emph{Order-independent baselines.} GR is greedy multi-partite matching~\cite{Zhang2015Multipartite}, which equals MB-single without ties (Proposition~\ref{prop:greedytime}). CLIP~\cite{Saeedi2018CLIP} grows source-consistent clusters from strong links. Its paper does not fix how the link features combine, and we follow the authors' implementation, which ranks links by $0.5$ times the score plus $0.3$ times the strength (2 for strong, 1 for normal links). Both process pairs by score with ties broken by record identifier, so they are deterministic given the scores.
\item \emph{Mutual-best merging.} MB-single, MB-average and MB-complete run SC-Swoosh with the three linkages and blocking, and MB-centroid runs it with the centroid merge, which is not reducible.
\end{itemize}
We compute $\OPT$ exactly by an integer program with triangle constraints on every connected component of the graph of pairs with $\omega\ge\theta$ that has at most 30 records, and bound it with Algorithm~\ref{alg:lpbound} on larger components.

\subsubsection{Thresholds, orders and metrics} The threshold is tuned on ground truth in the same way for all methods. For each dataset $\theta^*$ is the value in $\{0.10,0.15,\dots,0.90\}$ that gives greedy the best pairwise F1. Because R-Swoosh with Boolean matches may prefer another threshold, we also run it at its own best threshold, chosen the same way. RS, SEQ and every MB variant run in 30 random processing orders. RS permutes the input and its scan of resolved records, SEQ permutes the sources, and SC-Swoosh permutes the records from which it starts its chains. We report:
\begin{itemize}
\item \emph{Order dependence}: the number of distinct outputs in the 30 runs, and the mean of $1-\mathrm{ARI}$ between the first run and each other run.
\item \emph{Accuracy}: pairwise precision, recall and F1 over the pairs of records placed in one entity, and $k$-tuple F1~\cite{Aberbach2024Multipartite}, in which a predicted entity with two or more records counts as correct only if it equals a true entity.
\item \emph{Quality}: $\sum_c\W_c/\sum_c\OPT_c$ over the components $c$, with $w(x,y)=\omega(x,y)$ if $\omega(x,y)\ge\theta^*$ and $0$ otherwise.
\item \emph{Cost}: the number of similarity evaluations, each a call of $\sigma$ or $\M$ on two records, and the running time.
\end{itemize}

\subsection{Order Dependence and Forks}
\label{sec:exp-order}

\begin{figure}[t]
\centering
\includegraphics[width=\columnwidth]{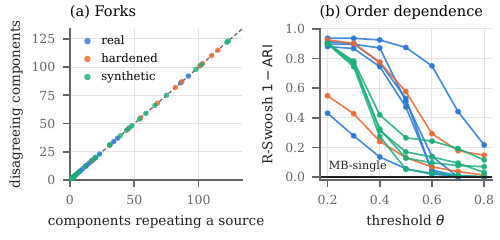}
\caption{(a) One point per dataset and threshold $\theta\in\{0.2,\dots,0.8\}$: components of the $\theta$-graph that repeat a source, against components on which the 30 runs of R-Swoosh disagree. (b) Mean $1-\mathrm{ARI}$ between runs of R-Swoosh against $\theta$, one line per dataset. MB-single gave one output in every order at every threshold (black line), except on Geographic-H at $\theta\le 0.6$, where tied scores give two.}
\label{fig:forks}
\end{figure}

In this section we examine whether existing methods depend on the processing order and whether forks account for it. R-Swoosh returned 30 different outputs in 30 orders on every dataset, both at $\theta^*$ and at its own best threshold, and SEQ returned 14 to 30 (open markers in Figure~\ref{fig:dense}). The differences are large. On Alaska the mean $1-\mathrm{ARI}$ between runs of R-Swoosh is $0.90$ to $0.92$, and on Alaska cameras SEQ's pairwise F1 ranges from $0.46$ to $0.63$ depending only on the order of the sources. Order dependence also costs accuracy. Even at its own best threshold, the mean pairwise F1 of R-Swoosh is below greedy's on every dataset (Figure~\ref{fig:dense}a), and so is its best run, by $0.002$ (NC Voters 5) to $0.33$ (Alaska cameras).

Theorem~\ref{thm:fork} says that a component of the $\theta$-graph whose records come from different sources contains no fork and must be resolved identically in every order, while a component that repeats a source may contain one. Figure~\ref{fig:forks}a tests this at every dataset and threshold from $0.2$ to $0.8$, 77 settings in all. The 30 runs of R-Swoosh disagreed on all 2,303 components that repeat a source and on none of the 15,126 source-consistent components. In the four settings without a component that repeats a source, R-Swoosh returned a single output, as the theorem requires. Order dependence falls as the threshold rises and removes forks (Figure~\ref{fig:forks}b), and it grows with the sibling rate of the synthetic data, from $0.05$ at $\rho=0$ to $0.26$ at $\rho=0.4$ at $\theta^*$.

\begin{table}[t]
\caption{Forks of the input at $\theta^*$, each a record with two or more matching partners from one source. A fork is \emph{recoverable} if the true match outscores the other partners, \emph{inverted} if another partner scores at least as high, and \emph{spurious} if none is a true match. Correct: recoverable forks in which the record ends with its true match (R-Swoosh: mean over 10 orders).}
\label{tab:forks}
\footnotesize\setlength{\tabcolsep}{3pt}
\input{tables/forks}
\end{table}

Forks are also where order dependence costs accuracy. Table~\ref{tab:forks} examines all 17,534 forks of the input at $\theta^*$. Because a source is duplicate-free, at most one of a record's partners from one source is its true match, and in 70\% of the forks that match has the highest score. These recoverable forks are exactly where mutual-best merging helps. Greedy places the record with its true match in 91\% of them, while R-Swoosh does so in 36\%, because its Boolean match keeps whichever partner it meets first. Greedy misses the other 9\% because the two entities already share a source, which in 85\% of these cases is the source of the record or of its true match.

The texts show what causes forks. On Geographic most forks pair a place with a related place that scores far below the true match, such as Niagara-on-the-Lake with Niagara Falls. Inverted forks need a name that is ambiguous without its qualifier. A GeoNames record Oxford scores $0.541$ with Oxford, Connecticut in DBpedia and only $0.534$ with its true match Oxford, Mississippi. On Alaska the impostors are model variants that differ in one character, such as the Canon SX160 for the SX170, and on NC Voters 5-H they are siblings whose postcode differs in one digit and which outscore a true record with typos. Spurious forks arise when the record's entity is missing from the source, so that the record matches its neighbours instead, as the NYT record Manhattan matches New York and SoHo in GeoNames, which has no record of Manhattan. Inverted and spurious forks are limits of the similarity rather than of the algorithm, and their share grows with the difficulty of the data, from 5\% of the forks on Geographic to half on Alaska monitor.

\subsection{Conditions for a Unique Answer}
\label{sec:exp-unique}

\begin{table}[t]
\caption{The conditions of Theorem~\ref{thm:mutualbest}. Violations: share of up to 4,000 sampled triples $(r,s,t)$ in which $\sigma(\mergef(r,s),t)$ exceeds both $\sigma(r,t)$ and $\sigma(s,t)$, for the centroid and concatenation merges. Linkage merges never violate it. Tied best partner: records whose best matching partner at $\theta^*$ is not unique, and among them those whose tied partners share a source (forks). Outputs: distinct outputs in 30 orders.}
\label{tab:conditions}
\footnotesize\setlength{\tabcolsep}{3pt}
\input{tables/conditions}
\end{table}

In this section we test the two conditions of Theorem~\ref{thm:mutualbest}. With single, average or complete linkage, which are reducible, mutual-best merging returned one output in all 30 orders on every dataset, with one exception (Table~\ref{tab:conditions}). On Geographic-H, MB-single returned two outputs that group eight records differently, because corrupted copies of short place names produce six records whose tied best partners share a source (Table~\ref{tab:conditions}). Such a tied fork can change the answer but need not. Geographic has four and NC Voters 5-H has one, and both still gave one output. On the other datasets no record is tied between partners of one source.

Reducibility fails for merges that consolidate records. On up to 4,000 sampled triples per dataset, the centroid merge violated it in 16\% to 62\% of the triples and the concatenation merge in 0.4\% to 34\%, most often on Alaska and the synthetic data, while linkage merges never do. MB-centroid then returned 20 to 30 outputs in 30 orders on every dataset except Geographic, where it returned 2. Consolidating merges are not useless, however. On Alaska cameras, MB-centroid has the best pairwise and $k$-tuple F1 of all methods, but its answer depends on the order. Theorem~\ref{thm:mutualbest} explains this trade-off between accuracy and uniqueness.

\subsection{Quality Against the Optimum}
\label{sec:rq3}

\begin{table}[t]
\caption{Certified bounds at $\theta^*$. Components: those with two or more records, those bounded by Algorithm~\ref{alg:lpbound} because they have more than 30 records, and the largest. Bound tight: share of components with 4 to 30 records on which the bound equals $\OPT$. Last columns: greedy's $\W$ divided by the bound of Algorithm~\ref{alg:lpbound} and by the pairwise relaxation $\mathrm{LP}$ of Zhang et al.}
\label{tab:bounds}
\footnotesize\setlength{\tabcolsep}{3pt}
\input{tables/bounds}
\end{table}

\begin{figure}[t]
\centering
\includegraphics[width=\columnwidth]{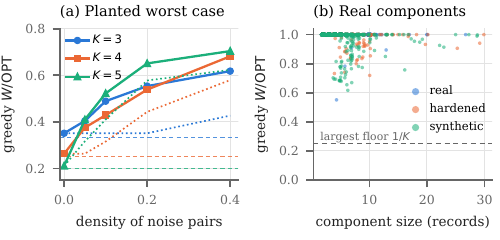}
\caption{(a) Greedy $\W/\OPT$ on the planted star of stars as random pairs are added: mean (solid) and minimum (dotted) over 20 seeds, and the floor $1/K$ (dashed). (b) Greedy $\W/\OPT$ on each of the 2,560 components with 2 to 30 records at $\theta^*$, against component size.}
\label{fig:quality}
\end{figure}

In this section we measure how close each method comes to $\OPT$. Geographic, Alaska and Geographic-H have a giant component with 874 to 2,477 records, which we bound with Algorithm~\ref{alg:lpbound}, as we do for three components of NC Voters 5-H. The bound is tight in practice (Table~\ref{tab:bounds}). It equals $\OPT$ on 99.9\% of the components where $\OPT$ is known, while the relaxation $\mathrm{LP}$ of Zhang et al.\ is about 10\% weaker on Alaska.

Greedy is far from its worst case (Figure~\ref{fig:dense}c). It attains at least $0.97$ of $\OPT$ on every dataset except Alaska, and at least $0.81$ there, against floors of $1/K$ between $0.04$ and $0.25$. Figure~\ref{fig:quality}b shows why. On the 2,560 components with 2 to 30 records, greedy is optimal on 94.6\% and within 10\% of $\OPT$ on 97.5\%, and its worst component reaches $0.55$. Greedy is not optimal for $\W$, though. CLIP and MB-centroid are ahead on Alaska, and average and complete linkage give up $\W$ because they do not maximise the sum of pairwise scores. R-Swoosh is worst on the giant components ($0.71$ on Geographic and $0.45$ to $0.50$ on Alaska), because with Boolean matches an early merge can block many later ones.

High $\W/\OPT$ does not imply accuracy. On Alaska greedy reaches over 80\% of the optimal $\W$ while its $k$-tuple F1 is $0.04$ to $0.11$ (Figure~\ref{fig:dense}b), so there the limit is the similarity, not the optimiser. Elsewhere greedy is the most accurate method or within $0.01$ of it in pairwise F1. The worst case needs planted instances. On the star of stars of Figure~\ref{fig:stars} with $\epsilon=0.05$, greedy attains $0.351$, $0.263$ and $0.211$ of $\OPT$ for $K=3,4,5$, just above $1/K$ (Figure~\ref{fig:quality}a). Adding random pairs between sources with probability $0.4$ and weights uniform in $[0,1]$ raises the mean ratio to $0.62$ to $0.70$ over 20 seeds, and even the worst seed attains $0.427$.

\begin{figure}[t]
\centering
\includegraphics[width=\columnwidth]{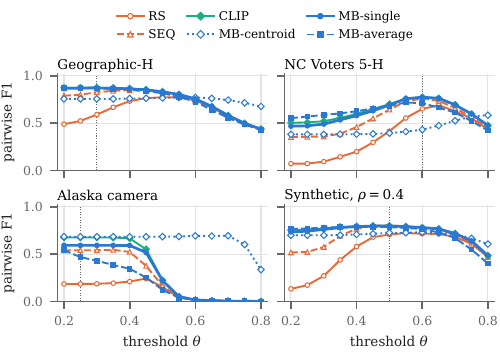}
\caption{Pairwise F1 against $\theta$ on four datasets, with $\theta^*$ dotted. RS, SEQ and MB-centroid are means over 5 orders. GR is within $0.005$ of MB-single and MB-complete is rarely above MB-average, so both are omitted. MB-centroid scores by cosine, so its threshold has another scale.}
\label{fig:threshold}
\end{figure}

These conclusions do not depend on tuning the threshold. Figure~\ref{fig:threshold} shows pairwise F1 for $\theta$ from $0.2$ to $0.8$ on four datasets, and the pattern holds on all 11. Over the 143 combinations of dataset and threshold, MB-single was never below R-Swoosh by more than $0.001$ or below SEQ by more than $0.007$, and it was ahead of them by a median of $0.10$ and $0.03$. The gap to R-Swoosh shrinks as forks disappear, from a median of $0.40$ at $\theta\le 0.4$ to $0.01$ at $\theta\ge 0.6$. The linkage matters at low thresholds, where single linkage chains records through weak pairs. There average linkage was more accurate by up to $0.19$ on NC Voters and the synthetic data, while CLIP was ahead by up to $0.08$ on Alaska.

\subsection{Cost}
\label{sec:exp-cost}

\begin{table}[t]
\caption{Cost of the unique answer: similarity evaluations and seconds on one core. RS is R-Swoosh without blocking.}
\label{tab:cost}
\footnotesize\setlength{\tabcolsep}{3pt}
\input{tables/cost}
\end{table}

\begin{figure}[t]
\centering
\includegraphics[width=\columnwidth]{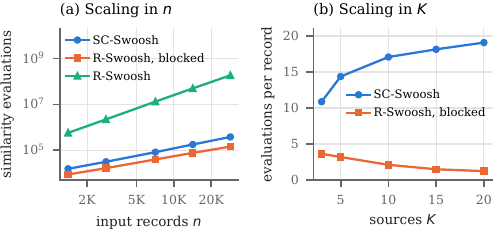}
\caption{(a) Evaluations against input records on NC Voters, $K=5$ (log scales). (b) Evaluations per record against $K$ on synthetic data.}
\label{fig:cost}
\end{figure}

In this section we measure the price of an order-independent answer. On NC Voters with 5 sources and 1,407 to 28,523 records, with the same blocking, SC-Swoosh makes 15K to 379K similarity evaluations and blocked R-Swoosh 8.7K to 144K, so SC-Swoosh makes 1.8 to 2.6 times as many (Table~\ref{tab:cost}a, Figure~\ref{fig:cost}a). Both grow about linearly, while unblocked R-Swoosh needs 185 million evaluations and 78 seconds on the largest input. The factor grows with the number of sources (Table~\ref{tab:cost}b, Figure~\ref{fig:cost}b). From 3 to 20 sources, SC-Swoosh's evaluations per record grow from 10.9 to 19.1 while blocked R-Swoosh's fall from 3.6 to 1.2. SC-Swoosh must find the best partner among a record's candidates, which grow with the number of sources, while R-Swoosh stops at the first match. Greedy is fastest (0.05 seconds on the largest input), but it needs all pairwise scores in advance and is limited to single linkage, while SC-Swoosh works with any reducible similarity on merged records.

\section{Related Work}
\label{sec:related}

\paragraph{Generic and declarative ER} Swoosh~\cite{BenjellounGMSWW09swoosh} and its successors study distributed resolution~\cite{BenjellounGGKLMT07dswoosh}, evolving rules~\cite{WhangG10evolving}, joint resolution of several entity types~\cite{WhangG12joint} and negative rules~\cite{WhangBG09negative}, and later work gives the framework algebraic foundations~\cite{SidloMLB14theoretical,GuoBKBL23generic}. Negative rules can express source-consistency, and that paper notes that valid results need not be unique, but it only proves that its algorithms return some valid result. Swoosh itself shows order dependence when Representativity fails, and Evolving Rules proves that Boolean hierarchical clustering is order dependent while a Representativity-like condition restores uniqueness~\cite{WhangG10evolving}. Declarative frameworks state constraints as rules. Matching dependencies yield a unique clean instance under a similarity-preservation condition that plays the role of Representativity~\cite{Fan2009MatchingRules,BertossiKL13matching}, and Dedupalog~\cite{ArasuReSuciu2009Dedupalog}, LACE~\cite{BienvenuCimaGutierrez2022LACE} and declarative entity linking~\cite{BurdickEtAl2015ICDT} can express constraints like ours but give up uniqueness in exchange. Different from these, we keep Swoosh's black-box functions, fix the constraint to one record per source, and characterise exactly when the answer is unique and how to make it so.

\paragraph{Multi-source ER and record linkage} For two duplicate-free sources, one-to-one matching algorithms have been compared extensively~\cite{Papadakis2022EDBT,Papadakis2023VLDBJ,GemmellRubinsteinChandra2011}. For several sources, the Leipzig group introduced source-consistent clustering~\cite{Nentwig2016Holistic,Saeedi2018CLIP,Saeedi2018FAMER,Lerm2021MSCDAP} and reported strong order effects when sources arrive incrementally~\cite{Saeedi2020Incremental}, and multi-party privacy-preserving linkage faces the same structure~\cite{Vatsalan2020Incremental,Christen2020LinkingSensitive}. Linking knowledge graphs and schema-free RDF sources needs unsupervised blocking and instance matching~\cite{Kejriwal2015SNSemanticWeb,KejriwalMiranker2015JWS,Kejriwal2021DNFBlocking}. Multi-partite matching has been cast as multidimensional assignment~\cite{KammerdinerSP22map} and as a max-weight problem with a greedy algorithm~\cite{Zhang2015Multipartite}, evaluated with $k$-tuple metrics~\cite{Aberbach2024Multipartite}, and recently used to repair the inconsistent groups produced by language-model matchers~\cite{Pires2026StrongMatchers}. In statistics, linking $K$ files without internal duplicates generalises Fellegi--Sunter~\cite{fellegi1969theory,sadinle2013generalized}, and Bayesian models place priors on $K$-partite matchings~\cite{AleshinGuendel2023Multifile,steorts2016bayesian}. These works give algorithms or models for the constrained problem, but none says when its answer is unique or how good a simple algorithm is. We answer both questions, and we correct the one published guarantee~\cite{Zhang2015Multipartite}.

\paragraph{Clustering and combinatorial optimisation} Partitioning a vertex-coloured graph into colourful components with the fewest deleted edges is NP-hard from three colours~\cite{Bruckner2012ColorfulComponents,Bruckner2013ILP}, and the variants that maximise the pairs inside components or minimise their number are APX-hard or hard to approximate within a power of $|V|$~\cite{AdamaszekPopa2015,AdamaszekBlinPopa2014}. Adamaszek et al.~\cite{AdamaszekBlinPopa2014} leave open the variant that maximises the edges kept, which is our objective with unit weights, and Theorem~\ref{thm:greedy} gives a tight factor of $1/K$ for its weighted form. Three-dimensional matching and $k$-set packing~\cite{karp1972reducibility,CramaSpieksma1992,HazanSafraSchwartz2006} explain why three sources are the boundary of tractability. Greedy algorithms for $k$-set packing lose a factor of about $k$, but they weigh whole sets, while our objective sums pairwise scores inside entities, so their analysis does not carry over. Constrained correlation clustering has constant-factor algorithms~\cite{vanZuylenWilliamson2009}. Order independence of reciprocal-nearest-neighbour merging under reducibility~\cite{Bruynooghe1977,Murtagh1983,Mullner2011,Sumengen2021} and of locally dominant matching~\cite{Preis1999,Hoepman2004} are classical. Different from these, we work with black-box match and merge functions and show that the source constraint preserves reducibility.

\section{Discussion and Future Work}
\label{sec:concl}
We extended the generic ER framework of Swoosh to $K$ duplicate-free sources. Enforcing one record per source removes Representativity, and with Boolean matches the answer is then unique exactly when no fork can arise. With reducible scores and no ties, merging only mutual-best pairs restores a unique answer, which equals greedy merging and is computed by SC-Swoosh without comparing records that the sources rule out. With single linkage it attains at least $1/K$ of an NP-hard optimum. On real and semi-synthetic benchmarks, forks explain all of R-Swoosh's order dependence. Several directions remain open.

First, greedy merging attains $1/K$ only on planted instances, so an average-case guarantee, for random processing orders or perturbed scores, could tell practitioners when a cheaper Boolean pipeline is safe. Second, SC-Swoosh uses $O(n^2)$ evaluations while R-Swoosh is optimal under ICAR, and finding mutual-best pairs with close to the lower bound of evaluations, or proving that a constant factor is necessary, would settle the price of order independence. Third, consolidating merges broke reducibility in up to 62\% of the sampled triples, and reducible consolidating merges, or bounds on how far the answer moves when reducibility fails slightly, would carry our guarantees to these pipelines, including those built on language-model matchers. Finally, when the answer is not unique, summarising $\SCR(I)$ and allowing a few duplicates per source are natural next steps.

\ifextended\else\AddToHook{shipout/after}{\ifnum\value{page}=13 \balance\fi}\fi 
\bibliographystyle{ACM-Reference-Format}
\bibliography{refs_build,refs_new}

\ifextended
\input{appendix}
\fi

\end{document}

%% file: tables/datasets.tex
\begin{tabular*}{\columnwidth}{@{\extracolsep{\fill}}lrrrrrrr@{}}
\toprule
Dataset & $K$ & Records & Entities & Multi & Pairs & $\theta^*$ & $k$-F1 \\
\midrule
Geographic & 4 & 3{,}054 & 820 & 786 & 21{,}245 & 0.20 & .974 \\
NC Voters 5 & 5 & 2{,}840 & 2{,}000 & 265 & 21{,}348 & 0.60 & .846 \\
NC Voters 10 & 10 & 3{,}069 & 2{,}000 & 158 & 22{,}171 & 0.60 & .724 \\
Alaska camera & 24 & 874 & 103 & 100 & 6{,}196 & 0.25 & .113 \\
Alaska monitor & 26 & 1{,}273 & 232 & 179 & 9{,}940 & 0.40 & .040 \\
\midrule
Geographic-H & 4 & 3{,}815 & 1{,}079 & 1{,}013 & 26{,}600 & 0.30 & .669 \\
NC Voters 5-H & 5 & 3{,}662 & 2{,}605 & 346 & 28{,}511 & 0.60 & .450 \\
\midrule
Synthetic $\rho=0$ & 5 & 1{,}190 & 400 & 362 & 8{,}434 & 0.50 & .972 \\
Synthetic $\rho=0.1$ & 5 & 1{,}310 & 438 & 392 & 9{,}226 & 0.45 & .862 \\
Synthetic $\rho=0.2$ & 5 & 1{,}391 & 473 & 430 & 9{,}912 & 0.45 & .756 \\
Synthetic $\rho=0.4$ & 5 & 1{,}590 & 540 & 485 & 11{,}107 & 0.50 & .611 \\
\bottomrule
\end{tabular*}

%% file: tables/forks.tex
\begin{tabular*}{\columnwidth}{@{\extracolsep{\fill}}lrrrrrr@{}}
\toprule
& & \multicolumn{3}{c}{Kind (\%)} & \multicolumn{2}{c}{Correct (\%)} \\
\cmidrule(lr){3-5}\cmidrule(l){6-7}
Dataset & Forks & Rec. & Inv. & Spur. & GR & RS \\
\midrule
Geographic & 3{,}178 & 95 & 2 & 3 & 100 & 40 \\
NC Voters 5 & 77 & 77 & 3 & 21 & 100 & 46 \\
NC Voters 10 & 228 & 87 & 0 & 12 & 100 & 44 \\
Alaska camera & 2{,}836 & 56 & 17 & 27 & 80 & 20 \\
Alaska monitor & 3{,}930 & 50 & 12 & 38 & 80 & 17 \\
\midrule
Geographic-H & 3{,}673 & 81 & 9 & 10 & 94 & 41 \\
NC Voters 5-H & 1{,}000 & 64 & 27 & 9 & 92 & 52 \\
\midrule
Synthetic $\rho=0$ & 130 & 82 & 10 & 8 & 96 & 50 \\
Synthetic $\rho=0.1$ & 636 & 71 & 21 & 8 & 91 & 47 \\
Synthetic $\rho=0.2$ & 679 & 70 & 24 & 7 & 89 & 50 \\
Synthetic $\rho=0.4$ & 1{,}167 & 62 & 33 & 5 & 85 & 48 \\
\midrule
All & 17{,}534 & 70 & 13 & 17 & 91 & 36 \\
\bottomrule
\end{tabular*}

%% file: tables/conditions.tex
\begin{tabular*}{\columnwidth}{@{\extracolsep{\fill}}lrrrrrr@{}}
\toprule
& \multicolumn{2}{c}{Violations (\%)} & \multicolumn{2}{c}{Tied best partner} & \multicolumn{2}{c}{Outputs in 30 orders} \\
\cmidrule(lr){2-3}\cmidrule(lr){4-5}\cmidrule(l){6-7}
Dataset & Centroid & Concat & Records & Forks & MB-single & MB-centroid \\
\midrule
Geographic & 24.5 & 0.9 & 318 & 4 & 1 & 2 \\
NC Voters 5 & 21.1 & 0.4 & 903 & 0 & 1 & 30 \\
NC Voters 10 & 15.7 & 0.6 & 1{,}111 & 0 & 1 & 30 \\
Alaska camera & 62.4 & 34.2 & 0 & 0 & 1 & 30 \\
Alaska monitor & 51.9 & 19.0 & 0 & 0 & 1 & 30 \\
\midrule
Geographic-H & 27.8 & 1.6 & 345 & 6 & 2 & 30 \\
NC Voters 5-H & 32.4 & 4.1 & 343 & 1 & 1 & 30 \\
\midrule
Synthetic $\rho=0$ & 34.1 & 16.8 & 34 & 0 & 1 & 20 \\
Synthetic $\rho=0.1$ & 35.1 & 21.0 & 37 & 0 & 1 & 30 \\
Synthetic $\rho=0.2$ & 39.4 & 23.9 & 5 & 0 & 1 & 30 \\
Synthetic $\rho=0.4$ & 37.6 & 21.9 & 36 & 0 & 1 & 30 \\
\bottomrule
\end{tabular*}

%% file: tables/bounds.tex
\begin{tabular*}{\columnwidth}{@{\extracolsep{\fill}}lrrrrrr@{}}
\toprule
& \multicolumn{3}{c}{Components} & Bound & \multicolumn{2}{c}{Greedy $\W$ /} \\
\cmidrule(lr){2-4}\cmidrule(l){6-7}
Dataset & All & LP & Largest & tight & Alg.~\ref{alg:lpbound} & $\mathrm{LP}$ \\
\midrule
Geographic & 135 & 1 & 2{,}477 & 100.0 & .999 & .999 \\
NC Voters 5 & 316 & 0 & 13 & 100.0 & .998 & .998 \\
NC Voters 10 & 228 & 0 & 27 & 100.0 & 1.000 & 1.000 \\
Alaska camera & 1 & 1 & 874 & -- & .825 & .745 \\
Alaska monitor & 2 & 1 & 1{,}229 & -- & .813 & .742 \\
\midrule
Geographic-H & 305 & 2 & 2{,}199 & 100.0 & .988 & .982 \\
NC Voters 5-H & 270 & 3 & 51 & 99.4 & .972 & .970 \\
\midrule
Synthetic $\rho=0$ & 337 & 0 & 19 & 100.0 & .998 & .998 \\
Synthetic $\rho=0.1$ & 311 & 0 & 29 & 100.0 & .988 & .988 \\
Synthetic $\rho=0.2$ & 313 & 0 & 29 & 100.0 & .981 & .981 \\
Synthetic $\rho=0.4$ & 350 & 0 & 18 & 100.0 & .972 & .972 \\
\bottomrule
\end{tabular*}

%% file: tables/cost.tex
\begin{tabular*}{\columnwidth}{@{\extracolsep{\fill}}rrrrrrrrr@{}}
\toprule
& & \multicolumn{2}{c}{SC-Swoosh} & \multicolumn{2}{c}{RS, blocked} & \multicolumn{2}{c}{RS} & GR \\
\cmidrule(lr){3-4}\cmidrule(lr){5-6}\cmidrule(lr){7-8}\cmidrule(l){9-9}
$K$ & $n$ & eval. & sec & eval. & sec & eval. & sec & sec \\
\midrule
\multicolumn{9}{@{}l}{\textit{(a) NC Voters, $K=5$, $\theta=0.6$}} \\
5 & 1{,}407 & 15.4K & 0.02 & 8.7K & 0.01 & 572K & 0.22 & 0.00 \\
5 & 2{,}840 & 31.2K & 0.05 & 16.4K & 0.03 & 2.2M & 0.88 & 0.00 \\
5 & 7{,}097 & 82.0K & 0.15 & 39.5K & 0.07 & 13.2M & 5.26 & 0.01 \\
5 & 14{,}199 & 178K & 0.40 & 76.1K & 0.14 & 50.0M & 20.12 & 0.02 \\
5 & 28{,}523 & 379K & 0.89 & 144K & 0.37 & 185.3M & 77.50 & 0.05 \\
\midrule
\multicolumn{9}{@{}l}{\textit{(b) Synthetic, 600 base entities, $\theta=0.5$}} \\
3 & 1{,}353 & 14.7K & 0.02 & 4.9K & 0.01 & 241K & 0.11 & 0.00 \\
5 & 2{,}149 & 30.9K & 0.05 & 6.9K & 0.02 & 540K & 0.28 & 0.00 \\
10 & 4{,}298 & 73.4K & 0.13 & 9.1K & 0.04 & 1.4M & 0.89 & 0.01 \\
15 & 6{,}528 & 118K & 0.22 & 9.7K & 0.08 & 2.3M & 1.71 & 0.02 \\
20 & 8{,}630 & 165K & 0.34 & 10.6K & 0.10 & 3.4M & 2.86 & 0.05 \\
\bottomrule
\end{tabular*}

%% file: appendix.tex

\appendix

\section{Details for Section~\ref{sec:model}}
\label{app:proofs}
\label{app:model}

Throughout the appendix, records carry base sets as in Section~\ref{sec:prelim}. The match function $\M$ looks only at the content of records, and base sets are merged by union, which is idempotent, commutative and associative. So if $\M$ and $\mergef$ satisfy ICAR on contents, they also satisfy ICAR on records with base sets, and the results of Swoosh~\cite{BenjellounGMSWW09swoosh} apply to them.

\subsection{Proof of Proposition~\ref{prop:icar}}

\emph{Idempotence.} If $r$ is source-consistent then $\base(r)\cup\base(r)=\base(r)$ is source-consistent, so $\MS(r,r)=\M(r,r)$ holds, and $\mergef(r,r)=r$ is unchanged.

\emph{Commutativity.} Both conditions in the definition of $\MS$ are symmetric in $r$ and $s$, and $\mergef$ is commutative.

\emph{Associativity.} The source-aware match only restricts when a merge is allowed. Whenever both $\mergef(r,\mergef(s,t))$ and $\mergef(\mergef(r,s),t)$ are defined under $\MS$, they are the records that $\mergef$ produces from the same arguments, and these are equal by Associativity of $\mergef$.

\emph{Representativity fails.} Take $a_1$ from source $A$ and $b_1,b_2$ from source $B$ with $\M(a_1,b_1)$ and $\M(a_1,b_2)$, as in Example~\ref{ex:fork}. Then $\MS(a_1,b_2)$ holds. Representativity would require $\MS(\mergef(a_1,b_1),b_2)$, but $\base(\mergef(a_1,b_1))\cup\{b_2\}$ holds two records of $B$. \qed

\subsection{Swoosh's result under the source-aware match}

\begin{proposition}\label{prop:erI}
Under $\MS$, with domination by inclusion of base sets, $ER(I)$ exists and is unique, but its records need not partition $I$. In Example~\ref{ex:fork}, $ER(I)=\{a_1b_1,\,a_1b_2\}$, which places $a_1$ in two entities.
\end{proposition}

\begin{proof}
Swoosh's proof that $ER(I)$ exists and is unique uses only that domination is a partial order~\cite[Prop.~2.1 and App.~A.1]{BenjellounGMSWW09swoosh}, and inclusion of base sets is one on records with distinct base sets. The records derivable from $I=\{a_1,b_1,b_2\}$ with $\MS$ are $a_1$, $b_1$, $b_2$, $a_1b_1$ and $a_1b_2$. Neither merged record can be extended, since $a_1b_1$ cannot absorb $b_2$ and $a_1b_2$ cannot absorb $b_1$. A set that dominates every derivable record must therefore contain both $a_1b_1$ and $a_1b_2$, and $\{a_1b_1,a_1b_2\}$ already dominates all five. So it is the smallest such set, and $a_1$ belongs to two of its records.
\end{proof}

\subsection{Proof of Lemma~\ref{lem:normal}}

In Definition~\ref{def:scr}, a record is derivable if it is built by merges allowed by $\MS$ in which every input record is used once, so that its merge tree has distinct leaves. Every record built by a step, by R-Swoosh or by any algorithm in this paper is of this kind. Swoosh also allows merge trees that reuse an input record. Under full ICAR such a tree can be rearranged to use each record once, but the argument relies on Representativity, which $\MS$ lacks.

\emph{Every reachable normal form is a resolution.} The initial state $I$ has base sets that partition $I$, and a step replaces two records by one whose base set is the union of theirs, so every reachable state has base sets that partition $I$. Every record of a reachable state was built by steps, each of which required $\MS$, so it is derivable with $\MS$ and $\mergef$. In a normal form no two records satisfy $\MS$. These are the three conditions of Definition~\ref{def:scr}.

\emph{Every resolution is a reachable normal form.} Let $P\in\SCR(I)$. Each $p\in P$ is derivable, so it has a merge tree whose leaves are distinct input records and whose internal nodes are merges allowed by $\MS$. The base sets of the records of $P$ are disjoint, so the trees of different records use disjoint input records. Performing the merges of each tree bottom-up, one tree after another, is a sequence of steps from $I$, and it ends in the state $P$. No two records of $P$ match under $\MS$, so $P$ is a normal form. \qed

\subsection{Proof of Proposition~\ref{prop:rswoosh}}

(i) R-Swoosh removes both records of every merge it performs and keeps their merge, so its working set is always a state, every merge is a step, and it stops only when no two records match under $\MS$. By Lemma~\ref{lem:normal} it returns a resolution. (ii) In the fork of Example~\ref{ex:fork}, the only possible steps merge $a_1$ with $b_1$ or $a_1$ with $b_2$, after which no step is possible, so it has exactly the two resolutions $\{a_1b_1,b_2\}$ and $\{a_1b_2,b_1\}$, and R-Swoosh returns whichever its first comparison produces. Take $m$ disjoint copies of the fork whose records never match across copies. Each copy ends in one of its two resolutions independently of the others, which gives $2^m$ resolutions on $3m$ records. \qed

We use Newman's lemma~\cite{Newman1942} in the following form. Let $\to$ be a relation on states with no infinite chain $X_0\to X_1\to\cdots$. If for every reachable $X$ with $X\to Y_1$ and $X\to Y_2$ there is a state $Z$ with $Y_1\to^* Z$ and $Y_2\to^* Z$, then every reachable state leads to exactly one normal form.

Merging always terminates, because every step removes one record.

\subsection{Proof of Theorem~\ref{thm:fork}}

\emph{No reachable fork implies a unique resolution.} Let $X$ be a reachable state with two different steps $X\to Y_1$ and $X\to Y_2$.
\begin{itemize}
\item If the steps merge disjoint pairs $r,s$ and $u,v$, then neither merge changes the other pair. After merging $r$ with $s$, the records $u$ and $v$ are still present and $\MS(u,v)$ still holds, and symmetrically. Doing both merges in either order gives the same state $Z$.
\item If the steps share a record, merging $r$ with $s$ or $r$ with $t$, then $X$ contains no fork, so $\base(r)\cup\base(s)\cup\base(t)$ is source-consistent. Representativity of $\M$ gives $\M(\mergef(r,s),t)$, and the union of base sets is source-consistent, so $\MS(\mergef(r,s),t)$ holds. In the same way $\MS(\mergef(r,t),s)$ holds. Commutativity and Associativity of $\mergef$ give $\mergef(\mergef(r,s),t)=\mergef(\mergef(r,t),s)$, so one further step from $Y_1$ and from $Y_2$ reaches the same state.
\end{itemize}
By Newman's lemma the input has a unique reachable normal form, and by Lemma~\ref{lem:normal} it is the unique source-consistent resolution. Every run of R-Swoosh returns a resolution (Proposition~\ref{prop:rswoosh}), so it returns this one under every order.

\emph{A reachable fork implies two resolutions.} Let a reachable state $X$ contain a fork $r,s,t$. Merge $r$ with $s$ and continue with any steps until a normal form $P_1$ is reached. Base sets only grow, so $P_1$ places $r$ and $s$ in one entity. In the same way, merging $r$ with $t$ first leads to a normal form $P_2$ that places $r$ and $t$ in one entity. Every record built with $\MS$ is source-consistent. If $P_1=P_2$, the entity containing $r$ would contain $\base(r)\cup\base(s)\cup\base(t)$, which is not source-consistent. So $P_1\neq P_2$, and both are resolutions by Lemma~\ref{lem:normal}. \qed

\subsection{Proof of Corollary~\ref{cor:nobind}}

Under ICAR, Swoosh shows that R-Swoosh run with $\M$ returns $ER(I)$, defined with merge domination, under which $r$ is dominated by $s$ when $\mergef(r,s)=s$~\cite{BenjellounGMSWW09swoosh}. Two facts follow. First, R-Swoosh returns a set whose base sets partition $I$ (as in Proposition~\ref{prop:rswoosh}), so the base sets of the records of $ER(I)$ partition $I$. Second, every record $r$ derivable with $\M$ is dominated by some $e\in ER(I)$, so $\base(r)\subseteq\base(e)$. Since $\base(r)$ is non-empty and the base sets of $ER(I)$ are disjoint, this $e$ is unique, and we write it $e(r)$.

Assume that every record of $ER(I)$ is source-consistent. Let $r$ and $s$ be records derivable with $\M$ and suppose $\M(r,s)$. Then $\mergef(r,s)$ is derivable, so $\base(r)\cup\base(s)\subseteq\base(e(\mergef(r,s)))$, and therefore $e(r)=e(s)=e(\mergef(r,s))$ and $\base(r)\cup\base(s)$ is source-consistent. Two consequences follow.
\begin{itemize}
\item \emph{R-Swoosh behaves identically with $\M$ and with $\MS$.} Every comparison that R-Swoosh makes is between derivable records, and by the argument above $\M(r,s)$ implies $\MS(r,s)$, while $\MS$ always implies $\M$. So under any fixed processing order the two runs make the same comparisons with the same outcomes, and R-Swoosh with $\MS$ returns $ER(I)$, which is therefore a source-consistent resolution.
\item \emph{No fork is reachable.} Records of a state reachable with $\MS$ are derivable with $\M$. If $r$ matches $s$ and $t$ under $\MS$, then $e(r)=e(s)=e(t)$, so $\base(r)\cup\base(s)\cup\base(t)\subseteq\base(e(r))$ is source-consistent.
\end{itemize}
By Theorem~\ref{thm:fork} the resolution is unique, so $\SCR(I)=\{ER(I)\}$. \qed

\subsection{The condition of Corollary~\ref{cor:nobind} is not necessary}

\begin{example}[A unique resolution although $ER(I)$ repeats a source]\label{ex:converse}
Let $a_1,a_2$ come from source $A$ and $b_1$ from source $B$, and let $\M(a_1,b_1)$ and $\M(\mergef(a_1,b_1),a_2)$ hold while neither $a_1$ nor $b_1$ matches $a_2$. ICAR allows this, since Representativity only asks a merged record to keep the matches of its parts. The introductory example of Swoosh shows the pattern, where two merged records together hold the phone number and the e-mail address of a third record that neither of them matched. Swoosh's result is $\{a_1b_1a_2\}$, which repeats source $A$. Under $\MS$, the only step merges $a_1$ with $b_1$, after which $a_1b_1$ cannot absorb $a_2$. No fork is reachable, and $\SCR(I)=\{\{a_1b_1,a_2\}\}$.
\end{example}

\subsection{Proof of Proposition~\ref{prop:hard}}

\emph{Two sources.} With $K=2$ every entity of a source-consistent partition has at most one record of each source, so the entities with two records form a matching between the two sources, and $\W$ is the weight of that matching. Hence $\OPT$ is the maximum weight of a bipartite matching, which is computable in polynomial time.

\emph{Three or more sources.} In Colorful Components~\cite{Bruckner2012ColorfulComponents} we are given a graph whose vertices have colours, and we must delete as few edges as possible so that no connected component contains two vertices of the same colour. It is NP-hard already with three colours. Given such a graph with edge set $E$, make each colour a source, give weight $1$ to every edge between vertices of different colours and weight $0$ to every other pair, and let $E_=$ be the edges between vertices of the same colour. Any solution of Colorful Components deletes all of $E_=$, and its components form a source-consistent partition that contains every kept edge. Conversely, given a source-consistent partition, deleting every edge that is not inside an entity leaves components that lie inside entities and are therefore colourful. So the fewest deletions equal $|E|-\OPT$, and computing $\OPT$ is NP-hard for $K=3$. Sources with no records extend this to every $K\ge 3$.

With $0/1$ weights the best partition can be taken to be a resolution for single linkage at $\theta=1$. Splitting each entity into the connected components of its weight-one pairs keeps $\W$, and each part is then derivable by merging along a spanning tree. Merging two parts whenever $\MS$ holds never lowers $\W$, and it ends in a normal form. So the problem stays NP-hard when $\OPT$ is taken over resolutions.

\section{Details for Section~\ref{sec:unique}}
\label{app:unique}
\label{app:algo}

\subsection{Proofs of Lemmas~\ref{lem:reducS} and~\ref{lem:stay}}

\begin{proof}[Proof of Lemma~\ref{lem:reducS}]
Let $r,s,t$ be records. If $\mergef(r,s)$ and $t$ are not compatible, then $\sigma^S(\mergef(r,s),t)=-\infty$ and there is nothing to show. Otherwise $r$ and $s$ are each compatible with $t$, because their source sets are subsets of that of $\mergef(r,s)$. Then $\sigma^S$ equals $\sigma$ on all three pairs, and reducibility of $\sigma$ gives the inequality.
\end{proof}

\begin{proof}[Proof of Lemma~\ref{lem:stay}]
Without ties every record has at most one best partner with score at least $\theta$, so two different mutual-best pairs with such scores are disjoint, and $u,v\notin\{r,s\}$. After the merge, the only new record is $w=\mergef(u,v)$, and $u$ and $v$ are gone. By Lemma~\ref{lem:reducS}, $\sigma^S(r,w)\le\max(\sigma^S(r,u),\sigma^S(r,v))$, which is less than $\sigma^S(r,s)$ because $s$ was the unique best partner of $r$. All other scores involving $r$ are unchanged, so $s$ is still the best partner of $r$, and by the same argument $r$ is still the best partner of $s$.
\end{proof}

\subsection{Proof of Proposition~\ref{prop:greedytime}}

\begin{proof}
Under single linkage the score of two entities is the highest score of a candidate pair between them, so the best compatible pair of entities is joined by the heaviest unscanned candidate pair between two different compatible entities. A pair that lies inside one entity, or joins two incompatible entities, stays so, because entities only grow. Sorting $H$ takes $O(|H|\log|H|)$ time, and a union-find structure that stores the source set of each entity tests and updates compatibility in $O(K)$ time per pair.
\end{proof}

\subsection{Proof of Theorem~\ref{thm:mutualbest}}

Let $X$ be a reachable state with two different mutual-best steps, merging $r,s$ and merging $u,v$. The pairs are disjoint (Lemma~\ref{lem:stay}). After either merge, the other pair is still mutual best with score at least $\theta$, so it can be merged next, and doing both merges in either order gives the same state. Merging terminates, so by Newman's lemma all runs of mutual-best merging end in the same state $P$.

\emph{$P$ is a source-consistent resolution.} Every step merged a pair with $\sigma^S\ge\theta$, which means $\MS$ held, so $P$ is a reachable state. If $P$ contained a pair with $\sigma^S\ge\theta$, the pair with the highest score in $P$ would be mutual best, since without ties neither of its records has a better partner, and mutual-best merging would not have stopped. So no two records of $P$ match under $\MS$, and $P$ is a normal form, hence a resolution by Lemma~\ref{lem:normal}.

\emph{$P$ is the output of greedy merging.} Greedy merging merges the pair with the highest $\sigma^S$ in the current state, as long as that score is at least $\theta$. This pair is mutual best, so greedy merging is one run of mutual-best merging and ends in $P$. \qed

\subsection{Both conditions of Theorem~\ref{thm:mutualbest} are needed}

\begin{example}[Ties]\label{ex:ties}
Take the fork of Example~\ref{ex:fork}, let $\theta=0.5$, and let $\sigma(a_1,b_1)$ and $\sigma(a_1,b_2)$ both equal $0.9$. Both $a_1,b_1$ and $a_1,b_2$ are mutual best, since no record has a strictly better partner, and the two runs return $\{a_1b_1,b_2\}$ and $\{a_1b_2,b_1\}$. A fixed tie-breaking rule, for example by record identifiers, restores uniqueness but makes the answer depend on the identifiers.
\end{example}

\begin{example}[A non-reducible merge]\label{ex:nonreducible}
Take $x$ and $v$ from source $A$, $y$ from source $B$ and $u$ from source $C$, and let $\theta=0.5$. Let $\sigma$ be single linkage over the scores $\sigma(x,y)=0.9$, $\sigma(u,v)=0.8$, $\sigma(y,v)=0.3$, $\sigma(y,u)=0.2$ and $\sigma(x,u)=0.1$, except that the merged record $xy$ scores $\sigma(xy,u)=0.95>\max(\sigma(x,u),\sigma(y,u))$. Initially $x,y$ and $u,v$ are both mutual best. Merging $x$ with $y$ first makes $xy$ and $u$ mutual best, because $xy$ and $v$ are incompatible, and ends in $\{xyu,\,v\}$. Merging $u$ with $v$ first leaves $x,y$ mutual best, and after their merge $xy$ and $uv$ are incompatible, so the run ends in $\{xy,\,uv\}$.
\end{example}

In an exhaustive check of all merge orders on small random instances, a non-reducible ``boosted'' linkage gave more than one end state in 16 of 300 instances, while single, average and complete linkage always gave one.

\subsection{Proof of Lemma~\ref{lem:chain}}

As in Section~\ref{sec:algo}, the \emph{state} of SC-Swoosh is the set of its active and retired records, whose base sets always partition $I$. By Lemma~\ref{lem:reducS} we may work with $\sigma^S$, which equals $\sigma$ on compatible records and $-\infty$ otherwise.

\emph{Invariant.} At the start of every iteration, every chain record is active, $c_{i+1}$ is the best partner of $c_i$ for every $i<h$, and $\sigma(c_1,c_2)<\sigma(c_2,c_3)<\cdots<\sigma(c_{h-1},c_h)$, all at least $\theta$. It holds trivially for chains of length $0$ and $1$. Let $x=c_h$ and let $y$ be its best partner, if any.
\begin{itemize}
\item \emph{Push.} Suppose $h\ge 2$ and $y\neq c_{h-1}$. The record $c_{h-1}$ is active, compatible with $x$ and scores $\sigma(c_{h-1},x)\ge\theta$, so it is a candidate for $x$. With no ties, $\sigma(x,y)>\sigma(c_{h-1},x)$. Moreover $y$ is not on the chain. If $y=c_i$ with $i<h-1$, then $\sigma(c_i,x)=\sigma(x,y)>\sigma(c_{h-1},x)>\sigma(c_i,c_{i+1})$, so $x$, which is active and compatible with $c_i$, would beat $c_{i+1}$ as the partner of $c_i$, a contradiction. So pushing $y$ keeps the invariant. For $h=1$ the push is immediate.
\item \emph{Merge.} Suppose $y=c_{h-1}$, and let $w=\mergef(x,y)$. For every $i<h-2$ the record $c_{i+1}$ is still active and differs from $x$ and $y$. The only new candidate for $c_i$ is $w$, and by Lemma~\ref{lem:reducS}, $\sigma^S(c_i,w)\le\max(\sigma^S(c_i,x),\sigma^S(c_i,y))<\sigma(c_i,c_{i+1})$, because $c_{i+1}$ was the unique best partner of $c_i$. So $c_{i+1}$ is still its best partner, and the remaining scores are unchanged.
\item \emph{Retirement.} If $x$ has no best partner then $h=1$, since for $h\ge 2$ the record $c_{h-1}$ is a candidate for $x$. Retiring $x$ empties the chain.
\end{itemize}

\emph{Retired records stay final.} When $x$ is retired, every active record scores below $\theta$ with it under $\sigma^S$. Every record created later is a merge of active records, so by Lemma~\ref{lem:reducS} and induction it also scores below $\theta$ with $x$. Hence every retired record scores below $\theta$ with every other record of every later state, retired or active. \qed

\subsection{Proof of Theorem~\ref{thm:algo}}

\emph{Every merge is a mutual-best step.} When $x$ and $y=c_{h-1}$ are merged, $y$ is the best partner of $x$ among active records and, by the invariant, $x$ is the best partner of $y$. Retired records score below $\theta\le\sigma(x,y)$ with both. So $x$ and $y$ are mutual best in the state, with score at least $\theta$.

\emph{The output.} The run of SC-Swoosh is therefore a run of mutual-best merging on its states. When it stops, all records are retired, and any two of them score below $\theta$, so no mutual-best step is possible. By Theorem~\ref{thm:mutualbest} the output is the unique end state of mutual-best merging, which is the output of greedy merging.

\emph{Cost.} Each iteration makes one best-partner query and ends with a retirement, a merge or a push of $y$. There are at most $n$ retirements, one per output entity, and at most $n-1$ merges. A record leaves the chain only by being merged or retired, after which it is inactive, so every record is pushed at most once, counting the pushes onto an empty chain. At most $2n-1$ records ever exist, so there are at most $2n-1$ pushes. Hence there are at most $4n-2$ iterations. There are never more than $n$ active records, so each query calls $\sigma$ at most $n-1$ times, which gives at most $(4n-2)(n-1)$ calls.

\emph{No incompatible pair is evaluated.} A query skips every active record whose source set meets that of $x$ before calling $\sigma$. A record that covers all $K$ sources is incompatible with every other record, so its query makes no call and retires it. \qed

\subsection{Proof of Proposition~\ref{prop:lower}}

We consider deterministic algorithms that see records only through $\sigma$, $\mergef$ and their sources, and that call $\mergef$ only on two records that they have seen to score at least $\theta$, since $\mergef$ is defined only for matching records.

Fix source sizes $n_1,\dots,n_K$ and $\theta\in(0,1)$. Let $I_0$ give the pairs of records from different sources distinct scores in $(0,\theta)$, and let $\sigma$ be single linkage over these scores, which is reducible and has no ties. On $I_0$ no two records match, so the algorithm never merges and evaluates $\sigma$ only on pairs of input records. Its correct output is $I_0$ itself, every record alone. Suppose it never evaluates some pair $x,y$ from different sources. Let $I_1$ be the same input except that $\sigma(x,y)$ is raised to a value in $(\theta,1)$ different from all other scores. Single linkage keeps $I_1$ reducible without ties, and its unique resolution merges $x$ with $y$ and leaves every other record alone. On $I_1$ the algorithm receives the same answer to every evaluation it made on $I_0$, so it runs identically and returns every record alone, which is wrong. So an algorithm that is always correct evaluates all $\sum_{k<l}n_kn_l$ pairs of records from different sources on $I_0$.

On an input where no pair scores at least $\theta$, every query of SC-Swoosh finds no partner and retires its record. The chain never holds more than one record, and each input record is queried once, against all compatible records that are still active. A pair $x,y$ from different sources is evaluated when the first of the two is retired, because the other is still active then, and never again, because the first is inactive afterwards. Pairs from the same source are never evaluated. So SC-Swoosh makes exactly $\sum_{k<l}n_kn_l$ evaluations. \qed

\subsection{Proof of Proposition~\ref{prop:blocking}}

\begin{proof}
The linkages are reducible for any fixed scores (Section~\ref{sec:prelim}). If no pair of $H$ joins $\base(r)$ and $\base(t)$, every score in the maximum, minimum or mean is $0$, so $\sigma(r,t)=0<\theta$, and such a record is never a best partner.
\end{proof}

\section{Details for Section~\ref{sec:quality}}
\label{app:quality}
\label{app:greedy}

Throughout this appendix greedy merging uses single linkage over $w$, its accepted pairs form the forest $F$, and its output is $G$, as in Section~\ref{sec:quality}.

\subsection{Proof of Proposition~\ref{prop:lprelax}}

\begin{proof}
The indicator vector of the pairs inside the entities of a source-consistent partition is feasible, and its value is the partition's $\W$. For $K=2$ the constraint matrix is the incidence matrix of a bipartite graph, which is totally unimodular, so $\mathrm{LP}$ has an integral optimum, which is a matching and hence a source-consistent partition. Example~\ref{ex:remark} gives a strict gap for $K=3$.
\end{proof}

\subsection{Details of the proof of Theorem~\ref{thm:greedy}}

For $\tau>0$ let $H_\tau$ be the set of pairs with weight at least $\tau$ and $F_\tau$ the set of pairs that greedy accepted with weight at least $\tau$.

\emph{$F_\tau$ is a maximal source-consistent forest for $H_\tau$.} Greedy scans all of $H_\tau$ before any lighter pair, so $F_\tau$ is its forest at the moment it finishes scanning $H_\tau$. Each tree of $F_\tau$ lies inside an output entity of greedy and is therefore source-consistent. A pair $e=(x,y)$ of $H_\tau$ that greedy rejected had, when it was scanned, $x$ and $y$ in one tree or in two trees whose union repeats a source. Trees only grow by merging, and two trees whose union repeats a source are never merged, so at the end of the scan of $H_\tau$ the pair still joins two records of one tree or two trees whose union repeats a source.

Let $\delta$ be an optimal solution of $\mathrm{LP}$, and let $\delta^\tau$ agree with $\delta$ on $H_\tau$ and be $0$ elsewhere. It is feasible, so Lemma~\ref{lem:countfrac} gives $\sum_{e\in H_\tau}\delta_e\le K|F_\tau|$. For non-negative numbers, $\sum_e w(e)\,\delta_e=\int_0^\infty\sum_{e:\,w(e)\ge\tau}\delta_e\,d\tau$, and in the same way $w(F)=\int_0^\infty|F_\tau|\,d\tau$. Hence
\begin{align*}
\OPT\;\le\;\mathrm{LP}&=\int_0^\infty\textstyle\sum_{e\in H_\tau}\delta_e\,d\tau\\
&\le K\int_0^\infty|F_\tau|\,d\tau\;=\;K\,w(F)\;\le\;K\,\W(G).
\end{align*}
So greedy attains at least $1/K$ of $\OPT$, and also of $\mathrm{LP}$. \qed

\subsection{Proof of Proposition~\ref{prop:stars}}

Let $a_0$ be a record of source $1$ and $\ell_2,\dots,\ell_K$ records of sources $2,\dots,K$, and give the pairs $(a_0,\ell_k)$ weight $1$. Each of these $K$ records $x$ also gets $K-1$ fresh records $f_{x,k}$, one from each source $k\neq\src(x)$, joined to $x$ by pairs of weight $1-\epsilon$. All other pairs have weight $0$. Every source then holds one record of $\{a_0,\ell_2,\dots,\ell_K\}$ and $K-1$ fresh records, $K$ in all. Figure~\ref{fig:stars} shows $K=3$.

\emph{Greedy.} It first scans the $K-1$ pairs of weight $1$. Each joins $a_0$'s entity with a record of a new source, so all are accepted, and they form the entity $E=\{a_0,\ell_2,\dots,\ell_K\}$, which holds one record of every source. Every pair of weight $1-\epsilon$ joins a record $x\in E$ to a fresh record whose source already appears in $E$, so all are rejected and the fresh records stay alone. Pairs among the $\ell_k$ have weight $0$, so $\W(G)=K-1$.

\emph{The optimum.} For each $x\in E$, the entity made of $x$ and its $K-1$ fresh records is source-consistent and worth $(K-1)(1-\epsilon)$, so $\OPT\ge K(K-1)(1-\epsilon)$. For the matching upper bound on $\mathrm{LP}$, group the pairs of positive weight by $k\in\{2,\dots,K\}$. Group $k$ holds $a_0\ell_k$, $a_0f_{a_0,k}$ and the $K-1$ pairs $\ell_kf_{\ell_k,j}$, and every pair of positive weight is in exactly one group. Let $d=\delta_{a_0\ell_k}$. The constraint for $a_0$ and source $k$ gives $\delta_{a_0f_{a_0,k}}\le 1-d$, and the constraint for $\ell_k$ and source $1$ gives $\delta_{\ell_kf_{\ell_k,1}}\le 1-d$. The other $K-2$ pairs of the group have value at most $1$. So group $k$ contributes at most
\[
d+2(1-\epsilon)(1-d)+(K-2)(1-\epsilon)\;\le\;K(1-\epsilon),
\]
because $2(1-\epsilon)\ge 1$. Summing over the $K-1$ groups gives $\mathrm{LP}\le K(K-1)(1-\epsilon)$, and $\OPT\le\mathrm{LP}$ closes the gap. \qed

The scores in this instance have ties, but greedy's output is the same for every order among tied pairs, and a small perturbation of the weights removes the ties without changing the run.

\subsection{Proof of Proposition~\ref{prop:sixrecords}}

Greedy accepts $a_1b_1$ and $a_1c_1$ and forms $\{a_1,b_1,c_1\}$. Then $a_1b_2$ and $b_2c_1$ would put $b_2$ with $b_1$, $a_2b_1$ would put $a_2$ with $a_1$, and $b_1c_2$ would put $c_2$ with $c_1$, so all are rejected. Since $w(b_1,c_1)=0$, $\W(G)=2$.

The partition $\{a_1,b_2,c_1\},\{a_2,b_1,c_2\}$ is source-consistent and contains the pairs $a_1b_2$, $a_1c_1$, $b_2c_1$, $a_2b_1$ and $b_1c_2$, worth $5-4\epsilon$. For the upper bound, write $\delta_1,\dots,\delta_6$ for the values of $\mathrm{LP}$ on $a_1b_1$, $a_1c_1$, $a_1b_2$, $a_2b_1$, $b_1c_2$ and $b_2c_1$. The constraints include $\delta_1+\delta_3\le 1$ (record $a_1$, source $B$), $\delta_1+\delta_4\le 1$ (record $b_1$, source $A$), and $\delta_2,\delta_5,\delta_6\le 1$. Then
\begin{align*}
\delta_1+(1-\epsilon)(\delta_3+\delta_4)&\le\delta_1+(1-\epsilon)(2-2\delta_1)\\
&=2(1-\epsilon)-(1-2\epsilon)\delta_1\;\le\;2(1-\epsilon),
\end{align*}
so the objective is at most $1+2(1-\epsilon)+2(1-\epsilon)=5-4\epsilon$. Hence $\OPT=\mathrm{LP}=5-4\epsilon$. Empty sources change neither greedy's run nor either optimum. \qed

\subsection{The repaired dual}

Placing each record's largest accepted weight on all of its $K-1$ dual constraints gives a feasible dual solution, and hence a weaker guarantee than Theorem~\ref{thm:greedy}.

\begin{proposition}\label{prop:repaired}
Greedy merging satisfies $\W(G)\ge\mathrm{LP}/(2(K-1))\ge\OPT/(2(K-1))$, certified by the repaired dual solution.
\end{proposition}

\begin{lemma}\label{lem:cover}
Let $x,y$ be a pair with $w(x,y)>0$ that greedy does not accept. When greedy scans it, $x$ or $y$ already has an accepted pair of weight at least $w(x,y)$.
\end{lemma}
\begin{proof}
Every pair accepted before the scan of $x,y$ weighs at least $w(x,y)$. If $x$ and $y$ are already in one entity, that entity has at least two records and is spanned by accepted pairs, so $x$ has one. Otherwise the two entities clash on a source, through records $x'$ in the entity of $x$ and $y'$ in the entity of $y$ with $\src(x')=\src(y')$. If the entity of $x$ is more than $\{x\}$, then $x$ has an accepted pair. If it is just $\{x\}$, then $x'=x$, and $y'\neq y$ because $\src(y)\neq\src(x)$. So the entity of $y$ has at least two records, and $y$ has an accepted pair.
\end{proof}

\begin{proof}
For each record $v$ let $m_v$ be the largest weight of an accepted pair at $v$, or $0$ if there is none, and set $\lambda_{v,k}=m_v$ for every source $k\neq\src(v)$, not only for the sources of $v$'s greedy partners. For an accepted pair, $w(x,y)\le m_x$. For any other pair of positive weight, Lemma~\ref{lem:cover} gives $w(x,y)\le\max(m_x,m_y)$. So $\lambda$ is feasible for the dual. Each $m_v>0$ is the weight of an accepted pair at $v$, and an accepted pair can play this role only for its two endpoints, so $\sum_v m_v\le 2\,w(F)$. Weak duality gives $\mathrm{LP}\le(K-1)\sum_v m_v\le 2(K-1)\,w(F)\le 2(K-1)\,\W(G)$.
\end{proof}

\subsection{Proof of Proposition~\ref{prop:lpbound}}

\begin{proof}
The indicator vector of a source-consistent partition, extended by $0$ on the added pairs of weight $0$, satisfies every source constraint and every triangle inequality, and its value is the partition's $\W$. So every round's optimum is at least $\OPT$. If $x$ is integral and no wedge is violated, the pairs with $x_e=1$ form a transitive relation, so they are the pairs inside the blocks of a partition. Wedges whose ends share a source are never violated, because the constraint of the middle record for that source bounds $x_{ab}+x_{bc}$ by $1$, and for the same reason no block holds two records of one source. The value of this partition is $U\ge\OPT$, so $U=\OPT$.
\end{proof}

\section{Details for Section~\ref{sec:exp}}
\label{app:exp}
\balance
\begin{table*}[t]
\caption{Exact values of Figure~\ref{fig:dense}, all methods on all datasets at $\theta^*$. (a) Distinct outputs in 30 random processing orders (det.: deterministic given the scores). (b) Pairwise F1 and (c) $k$-tuple F1, mean over the orders. (d) $\W/\OPT$ at $\theta^*$, mean over the orders. On datasets marked $\ast$ some components are bounded by Algorithm~\ref{alg:lpbound}, so the values in (d) are certified lower bounds. ``RS, own $\theta$'' runs R-Swoosh at its own best threshold, and its $\W$ is measured at $\theta^*$. GR and MB-single differ only in how they break ties. MB-single, MB-average and MB-complete are mutual-best merging with a reducible linkage, and the best value of each column is in bold. Cam and Mon are the Alaska verticals, and $\rho$ is the sibling rate of the synthetic data.}
\label{tab:dense}
\footnotesize\setlength{\tabcolsep}{4.2pt}
\input{tables/dense}
\end{table*}

\paragraph{Implementation of Algorithm~\ref{alg:lpbound}} We solve each linear program with the HiGHS solver through SciPy and allow at most $R=60$ rounds of cuts. Separation converged on every component, so no run stopped at the round limit. Components with at most 30 records are solved exactly by integer programming instead, and we report $\W$ divided by the sum, over components, of the exact optimum or the bound.

\paragraph{Validation} On 300 random small instances the bound was never below the exact optimum, with mean ratio $\OPT/\text{bound}$ of $0.9985$. On the star of stars with $K=3,4,5$ it equals $\OPT$. On the 1,482 components of the real and semi-synthetic data with 4 to 30 records, where the optimum is known, the bound equals it on 99.93\% of components, and the ratio of the summed optima to the summed bounds is $0.99996$. The largest programs, on the giant components of Alaska, had 27 to 41 thousand variables and 56 to 70 thousand triangle inequalities.

%% file: tables/dense.tex
\begin{tabular*}{\textwidth}{@{\extracolsep{\fill}}lrrrrrrrrrrr@{}}
\toprule
Method & Geo$^\ast$ & NCV5 & NCV10 & Cam$^\ast$ & Mon$^\ast$ & Geo-H$^\ast$ & NCV5-H$^\ast$ & $\rho{=}0$ & $\rho{=}.1$ & $\rho{=}.2$ & $\rho{=}.4$ \\
\midrule
\multicolumn{12}{@{}l}{\textit{(a) Distinct outputs in 30 random processing orders}} \\[1pt]
RS & 30 & 30 & 30 & 30 & 30 & 30 & 30 & 30 & 30 & 30 & 30 \\
RS, own $\theta$ & 30 & 30 & 30 & 30 & 30 & 30 & 30 & 30 & 30 & 30 & 30 \\
SEQ & 14 & 26 & 30 & 30 & 30 & 18 & 26 & 22 & 26 & 26 & 26 \\
CLIP & det. & det. & det. & det. & det. & det. & det. & det. & det. & det. & det. \\
GR & det. & det. & det. & det. & det. & det. & det. & det. & det. & det. & det. \\
MB-single & 1 & 1 & 1 & 1 & 1 & 2 & 1 & 1 & 1 & 1 & 1 \\
MB-average & 1 & 1 & 1 & 1 & 1 & 1 & 1 & 1 & 1 & 1 & 1 \\
MB-complete & 1 & 1 & 1 & 1 & 1 & 1 & 1 & 1 & 1 & 1 & 1 \\
MB-centroid & 2 & 30 & 30 & 30 & 30 & 30 & 30 & 20 & 30 & 30 & 30 \\
\midrule
\multicolumn{12}{@{}l}{\textit{(b) Pairwise F1, mean over orders}} \\[1pt]
RS & .664 & .939 & .932 & .189 & .114 & .594 & .648 & .948 & .818 & .776 & .712 \\
RS, own $\theta$ & .947 & .958 & .941 & .237 & .132 & .777 & .678 & .960 & .880 & .819 & .719 \\
SEQ & .977 & .958 & .969 & .542 & .395 & .846 & .762 & .979 & .912 & .867 & \textbf{.801} \\
CLIP & .992 & \textbf{.962} & \textbf{.972} & .676 & \textbf{.528} & \textbf{.876} & .774 & \textbf{.986} & \textbf{.928} & .877 & \textbf{.801} \\
GR & .991 & \textbf{.962} & \textbf{.972} & .593 & .466 & .871 & \textbf{.778} & \textbf{.986} & \textbf{.928} & \textbf{.878} & .799 \\
MB-single & .991 & \textbf{.962} & \textbf{.972} & .593 & .466 & .871 & .774 & \textbf{.986} & \textbf{.928} & \textbf{.878} & .799 \\
MB-average & \textbf{.993} & .949 & .952 & .469 & .314 & .868 & .712 & .980 & .922 & .872 & .787 \\
MB-complete & .992 & .936 & .921 & .320 & .288 & .862 & .651 & .972 & .920 & .863 & .772 \\
MB-centroid & .973 & .563 & .606 & \textbf{.709} & .450 & .757 & .431 & .901 & .829 & .757 & .726 \\
\midrule
\multicolumn{12}{@{}l}{\textit{(c) $k$-tuple F1, mean over orders}} \\[1pt]
RS & .431 & .794 & .662 & .005 & .014 & .307 & .328 & .911 & .712 & .608 & .494 \\
RS, own $\theta$ & .846 & .828 & .667 & .024 & .007 & .496 & .349 & .922 & .756 & .649 & .494 \\
SEQ & .944 & .822 & .696 & .088 & .041 & .639 & .416 & .950 & .831 & .721 & .593 \\
CLIP & \textbf{.975} & \textbf{.846} & \textbf{.724} & .215 & \textbf{.069} & \textbf{.670} & .441 & \textbf{.974} & \textbf{.868} & \textbf{.759} & \textbf{.618} \\
GR & .974 & \textbf{.846} & \textbf{.724} & .113 & .040 & .669 & \textbf{.450} & .972 & .862 & .756 & .611 \\
MB-single & .974 & \textbf{.846} & \textbf{.724} & .113 & .040 & \textbf{.670} & .445 & .972 & .862 & .756 & .611 \\
MB-average & \textbf{.975} & .787 & .602 & .091 & .022 & .632 & .314 & .949 & .838 & .731 & .573 \\
MB-complete & .971 & .745 & .499 & .050 & .029 & .609 & .237 & .922 & .834 & .703 & .540 \\
MB-centroid & .926 & .355 & .299 & \textbf{.275} & .047 & .477 & .165 & .779 & .633 & .525 & .467 \\
\midrule
\multicolumn{12}{@{}l}{\textit{(d) $\W/\OPT$, mean over orders ($\ast$: certified lower bound)}} \\[1pt]
RS & .712 & .982 & .960 & .450 & .501 & .755 & .902 & .977 & .923 & .914 & .924 \\
RS, own $\theta$ & .955 & .962 & .946 & .433 & .452 & .894 & .865 & .984 & .946 & .938 & .929 \\
SEQ & .992 & .993 & .995 & .755 & .746 & .976 & .953 & .993 & .986 & .976 & \textbf{.975} \\
CLIP & \textbf{.999} & \textbf{.998} & \textbf{1.000} & .860 & .823 & .983 & .967 & .998 & .980 & .973 & .962 \\
GR & \textbf{.999} & \textbf{.998} & \textbf{1.000} & .825 & .813 & \textbf{.988} & \textbf{.972} & \textbf{.998} & \textbf{.988} & \textbf{.981} & .972 \\
MB-single & \textbf{.999} & \textbf{.998} & \textbf{1.000} & .825 & .813 & .987 & \textbf{.972} & \textbf{.998} & \textbf{.988} & \textbf{.981} & .972 \\
MB-average & .999 & .980 & .976 & .618 & .552 & .976 & .899 & .989 & .972 & .959 & .946 \\
MB-complete & .998 & .965 & .937 & .428 & .512 & .962 & .829 & .977 & .961 & .926 & .930 \\
MB-centroid & .986 & .954 & .969 & \textbf{.908} & \textbf{.833} & .935 & .898 & .966 & .961 & .947 & .937 \\
\bottomrule
\end{tabular*}

%% file: main.bbl

\begin{thebibliography}{69}


\ifx \showCODEN    \undefined \def \showCODEN     #1{\unskip}     \fi
\ifx \showDOI      \undefined \def \showDOI       #1{#1}\fi
\ifx \showISBNx    \undefined \def \showISBNx     #1{\unskip}     \fi
\ifx \showISBNxiii \undefined \def \showISBNxiii  #1{\unskip}     \fi
\ifx \showISSN     \undefined \def \showISSN      #1{\unskip}     \fi
\ifx \showLCCN     \undefined \def \showLCCN      #1{\unskip}     \fi
\ifx \shownote     \undefined \def \shownote      #1{#1}          \fi
\ifx \showarticletitle \undefined \def \showarticletitle #1{#1}   \fi
\ifx \showURL      \undefined \def \showURL       {\relax}        \fi
\providecommand\bibfield[2]{#2}
\providecommand\bibinfo[2]{#2}
\providecommand\natexlab[1]{#1}
\providecommand\showeprint[2][]{arXiv:#2}

\bibitem[\protect\citeauthoryear{Aberbach, Kejriwal, and Shen}{Aberbach
  et~al\mbox{.}}{2024}]%
        {Aberbach2024Multipartite}
\bibfield{author}{\bibinfo{person}{Adin Aberbach}, \bibinfo{person}{Mayank
  Kejriwal}, {and} \bibinfo{person}{Ke Shen}.} \bibinfo{year}{2024}\natexlab{}.
\newblock \showarticletitle{Multipartite Entity Resolution: Motivating a
  {K}-Tuple Perspective (Student Abstract)}. In
  \bibinfo{booktitle}{\emph{Proceedings of the {AAAI} Conference on Artificial
  Intelligence}}, Vol.~\bibinfo{volume}{38}. \bibinfo{pages}{23434--23435}.
\newblock
\urldef\tempurl%
\url{https://doi.org/10.1609/aaai.v38i21.30417}
\showDOI{\tempurl}


\bibitem[\protect\citeauthoryear{Adamaszek, Blin, and Popa}{Adamaszek
  et~al\mbox{.}}{2015}]%
        {AdamaszekBlinPopa2014}
\bibfield{author}{\bibinfo{person}{Anna Adamaszek}, \bibinfo{person}{Guillaume
  Blin}, {and} \bibinfo{person}{Alexandru Popa}.}
  \bibinfo{year}{2015}\natexlab{}.
\newblock \showarticletitle{Approximation and Hardness Results for the Maximum
  Edges in Transitive Closure Problem}. In
  \bibinfo{booktitle}{\emph{Combinatorial Algorithms (IWOCA 2014)}}
  \emph{(\bibinfo{series}{LNCS})}, Vol.~\bibinfo{volume}{8986}.
  \bibinfo{publisher}{Springer}, \bibinfo{pages}{13--23}.
\newblock
\urldef\tempurl%
\url{https://doi.org/10.1007/978-3-319-19315-1_2}
\showDOI{\tempurl}


\bibitem[\protect\citeauthoryear{Adamaszek and Popa}{Adamaszek and
  Popa}{2015}]%
        {AdamaszekPopa2015}
\bibfield{author}{\bibinfo{person}{Anna Adamaszek} {and}
  \bibinfo{person}{Alexandru Popa}.} \bibinfo{year}{2015}\natexlab{}.
\newblock \showarticletitle{Algorithmic and Hardness Results for the Colorful
  Components Problems}.
\newblock \bibinfo{journal}{\emph{Algorithmica}} \bibinfo{volume}{73},
  \bibinfo{number}{2} (\bibinfo{year}{2015}), \bibinfo{pages}{371--388}.
\newblock
\urldef\tempurl%
\url{https://doi.org/10.1007/s00453-014-9926-0}
\showDOI{\tempurl}


\bibitem[\protect\citeauthoryear{Aleshin-Guendel and Sadinle}{Aleshin-Guendel
  and Sadinle}{2023}]%
        {AleshinGuendel2023Multifile}
\bibfield{author}{\bibinfo{person}{Serge Aleshin-Guendel} {and}
  \bibinfo{person}{Mauricio Sadinle}.} \bibinfo{year}{2023}\natexlab{}.
\newblock \showarticletitle{Multifile Partitioning for Record Linkage and
  Duplicate Detection}.
\newblock \bibinfo{journal}{\emph{J. Amer. Statist. Assoc.}}
  \bibinfo{volume}{118}, \bibinfo{number}{543} (\bibinfo{year}{2023}),
  \bibinfo{pages}{1786--1795}.
\newblock
\urldef\tempurl%
\url{https://doi.org/10.1080/01621459.2021.2013242}
\showDOI{\tempurl}
\showeprint[arxiv]{2110.03839}


\bibitem[\protect\citeauthoryear{Arasu, R{\'{e}}, and Suciu}{Arasu
  et~al\mbox{.}}{2009}]%
        {ArasuReSuciu2009Dedupalog}
\bibfield{author}{\bibinfo{person}{Arvind Arasu}, \bibinfo{person}{Christopher
  R{\'{e}}}, {and} \bibinfo{person}{Dan Suciu}.}
  \bibinfo{year}{2009}\natexlab{}.
\newblock \showarticletitle{Large-Scale Deduplication with Constraints Using
  {Dedupalog}}. In \bibinfo{booktitle}{\emph{Proceedings of the 25th {IEEE}
  International Conference on Data Engineering ({ICDE})}}.
  \bibinfo{pages}{952--963}.
\newblock
\urldef\tempurl%
\url{https://doi.org/10.1109/ICDE.2009.43}
\showDOI{\tempurl}


\bibitem[\protect\citeauthoryear{Benjelloun, Garcia-Molina, Gong, Kawai,
  Larson, Menestrina, and Thavisomboon}{Benjelloun et~al\mbox{.}}{2007}]%
        {BenjellounGGKLMT07dswoosh}
\bibfield{author}{\bibinfo{person}{Omar Benjelloun}, \bibinfo{person}{Hector
  Garcia-Molina}, \bibinfo{person}{Heng Gong}, \bibinfo{person}{Hideki Kawai},
  \bibinfo{person}{Tait~E. Larson}, \bibinfo{person}{David Menestrina}, {and}
  \bibinfo{person}{Sutthipong Thavisomboon}.} \bibinfo{year}{2007}\natexlab{}.
\newblock \showarticletitle{{D-Swoosh}: A Family of Algorithms for Generic,
  Distributed Entity Resolution}. In \bibinfo{booktitle}{\emph{27th
  International Conference on Distributed Computing Systems ({ICDCS} 2007)}}.
  \bibinfo{pages}{37}.
\newblock
\urldef\tempurl%
\url{https://doi.org/10.1109/ICDCS.2007.96}
\showDOI{\tempurl}


\bibitem[\protect\citeauthoryear{Benjelloun, Garcia-Molina, Menestrina, Su,
  Whang, and Widom}{Benjelloun et~al\mbox{.}}{2009}]%
        {BenjellounGMSWW09swoosh}
\bibfield{author}{\bibinfo{person}{Omar Benjelloun}, \bibinfo{person}{Hector
  Garcia-Molina}, \bibinfo{person}{David Menestrina}, \bibinfo{person}{Qi Su},
  \bibinfo{person}{Steven~Euijong Whang}, {and} \bibinfo{person}{Jennifer
  Widom}.} \bibinfo{year}{2009}\natexlab{}.
\newblock \showarticletitle{Swoosh: a generic approach to entity resolution}.
\newblock \bibinfo{journal}{\emph{The {VLDB} Journal}} \bibinfo{volume}{18},
  \bibinfo{number}{1} (\bibinfo{year}{2009}), \bibinfo{pages}{255--276}.
\newblock
\urldef\tempurl%
\url{https://doi.org/10.1007/s00778-008-0098-x}
\showDOI{\tempurl}


\bibitem[\protect\citeauthoryear{Bertossi, Kolahi, and Lakshmanan}{Bertossi
  et~al\mbox{.}}{2013}]%
        {BertossiKL13matching}
\bibfield{author}{\bibinfo{person}{Leopoldo~E. Bertossi},
  \bibinfo{person}{Solmaz Kolahi}, {and} \bibinfo{person}{Laks V.~S.
  Lakshmanan}.} \bibinfo{year}{2013}\natexlab{}.
\newblock \showarticletitle{Data Cleaning and Query Answering with Matching
  Dependencies and Matching Functions}.
\newblock \bibinfo{journal}{\emph{Theory of Computing Systems}}
  \bibinfo{volume}{52}, \bibinfo{number}{3} (\bibinfo{year}{2013}),
  \bibinfo{pages}{441--482}.
\newblock
\urldef\tempurl%
\url{https://doi.org/10.1007/s00224-012-9402-7}
\showDOI{\tempurl}


\bibitem[\protect\citeauthoryear{Bienvenu, Cima, and
  Guti{\'{e}}rrez-Basulto}{Bienvenu et~al\mbox{.}}{2022}]%
        {BienvenuCimaGutierrez2022LACE}
\bibfield{author}{\bibinfo{person}{Meghyn Bienvenu}, \bibinfo{person}{Gianluca
  Cima}, {and} \bibinfo{person}{V{\'{\i}}ctor Guti{\'{e}}rrez-Basulto}.}
  \bibinfo{year}{2022}\natexlab{}.
\newblock \showarticletitle{{LACE}: A Logical Approach to Collective Entity
  Resolution}. In \bibinfo{booktitle}{\emph{Proceedings of the 41st {ACM}
  {SIGMOD-SIGACT-SIGAI} Symposium on Principles of Database Systems ({PODS})}}.
  \bibinfo{pages}{379--391}.
\newblock
\urldef\tempurl%
\url{https://doi.org/10.1145/3517804.3526233}
\showDOI{\tempurl}


\bibitem[\protect\citeauthoryear{Binette and Steorts}{Binette and
  Steorts}{2022}]%
        {binette2022almost}
\bibfield{author}{\bibinfo{person}{Olivier Binette} {and}
  \bibinfo{person}{Rebecca~C. Steorts}.} \bibinfo{year}{2022}\natexlab{}.
\newblock \showarticletitle{(Almost) All of Entity Resolution}.
\newblock \bibinfo{journal}{\emph{Science Advances}} \bibinfo{volume}{8},
  \bibinfo{number}{12} (\bibinfo{year}{2022}), \bibinfo{pages}{eabi8021}.
\newblock
\urldef\tempurl%
\url{https://doi.org/10.1126/sciadv.abi8021}
\showDOI{\tempurl}
\showeprint[arxiv]{2008.04443}


\bibitem[\protect\citeauthoryear{Bruckner, H{\"u}ffner, Komusiewicz, and
  Niedermeier}{Bruckner et~al\mbox{.}}{2013}]%
        {Bruckner2013ILP}
\bibfield{author}{\bibinfo{person}{Sharon Bruckner}, \bibinfo{person}{Falk
  H{\"u}ffner}, \bibinfo{person}{Christian Komusiewicz}, {and}
  \bibinfo{person}{Rolf Niedermeier}.} \bibinfo{year}{2013}\natexlab{}.
\newblock \showarticletitle{Evaluation of {ILP}-Based Approaches for
  Partitioning into Colorful Components}. In
  \bibinfo{booktitle}{\emph{Experimental Algorithms (SEA 2013)}}
  \emph{(\bibinfo{series}{LNCS})}, Vol.~\bibinfo{volume}{7933}.
  \bibinfo{publisher}{Springer}, \bibinfo{pages}{176--187}.
\newblock
\urldef\tempurl%
\url{https://doi.org/10.1007/978-3-642-38527-8_17}
\showDOI{\tempurl}


\bibitem[\protect\citeauthoryear{Bruckner, H{\"u}ffner, Komusiewicz,
  Niedermeier, Thiel, and Uhlmann}{Bruckner et~al\mbox{.}}{2012}]%
        {Bruckner2012ColorfulComponents}
\bibfield{author}{\bibinfo{person}{Sharon Bruckner}, \bibinfo{person}{Falk
  H{\"u}ffner}, \bibinfo{person}{Christian Komusiewicz}, \bibinfo{person}{Rolf
  Niedermeier}, \bibinfo{person}{Sven Thiel}, {and} \bibinfo{person}{Johannes
  Uhlmann}.} \bibinfo{year}{2012}\natexlab{}.
\newblock \showarticletitle{Partitioning into Colorful Components by Minimum
  Edge Deletions}. In \bibinfo{booktitle}{\emph{Combinatorial Pattern Matching
  (CPM 2012)}} \emph{(\bibinfo{series}{LNCS})}, Vol.~\bibinfo{volume}{7354}.
  \bibinfo{publisher}{Springer}, \bibinfo{pages}{56--69}.
\newblock
\urldef\tempurl%
\url{https://doi.org/10.1007/978-3-642-31265-6_5}
\showDOI{\tempurl}


\bibitem[\protect\citeauthoryear{Bruynooghe}{Bruynooghe}{1977}]%
        {Bruynooghe1977}
\bibfield{author}{\bibinfo{person}{Michel Bruynooghe}.}
  \bibinfo{year}{1977}\natexlab{}.
\newblock \showarticletitle{M{\'e}thodes nouvelles en classification
  automatique de donn{\'e}es taxinomiques nombreuses}.
\newblock \bibinfo{journal}{\emph{Statistique et Analyse des Donn{\'e}es}}
  \bibinfo{volume}{2}, \bibinfo{number}{3} (\bibinfo{year}{1977}),
  \bibinfo{pages}{24--42}.
\newblock


\bibitem[\protect\citeauthoryear{Burdick, Fagin, Kolaitis, Popa, and
  Tan}{Burdick et~al\mbox{.}}{2015}]%
        {BurdickEtAl2015ICDT}
\bibfield{author}{\bibinfo{person}{Douglas Burdick}, \bibinfo{person}{Ronald
  Fagin}, \bibinfo{person}{Phokion~G. Kolaitis}, \bibinfo{person}{Lucian Popa},
  {and} \bibinfo{person}{Wang-Chiew Tan}.} \bibinfo{year}{2015}\natexlab{}.
\newblock \showarticletitle{A Declarative Framework for Linking Entities}. In
  \bibinfo{booktitle}{\emph{18th International Conference on Database Theory
  ({ICDT})}} \emph{(\bibinfo{series}{LIPIcs})}, Vol.~\bibinfo{volume}{31}.
  \bibinfo{pages}{25--43}.
\newblock
\urldef\tempurl%
\url{https://doi.org/10.4230/LIPIcs.ICDT.2015.25}
\showDOI{\tempurl}


\bibitem[\protect\citeauthoryear{Christen}{Christen}{2012}]%
        {Christen2012DataMatching}
\bibfield{author}{\bibinfo{person}{Peter Christen}.}
  \bibinfo{year}{2012}\natexlab{}.
\newblock \bibinfo{booktitle}{\emph{Data Matching: Concepts and Techniques for
  Record Linkage, Entity Resolution, and Duplicate Detection}}.
\newblock \bibinfo{publisher}{Springer}.
\newblock
\urldef\tempurl%
\url{https://doi.org/10.1007/978-3-642-31164-2}
\showDOI{\tempurl}


\bibitem[\protect\citeauthoryear{Christen, Ranbaduge, and Schnell}{Christen
  et~al\mbox{.}}{2020}]%
        {Christen2020LinkingSensitive}
\bibfield{author}{\bibinfo{person}{Peter Christen}, \bibinfo{person}{Thilina
  Ranbaduge}, {and} \bibinfo{person}{Rainer Schnell}.}
  \bibinfo{year}{2020}\natexlab{}.
\newblock \bibinfo{booktitle}{\emph{Linking Sensitive Data: Methods and
  Techniques for Practical Privacy-Preserving Information Sharing}}.
\newblock \bibinfo{publisher}{Springer}.
\newblock
\urldef\tempurl%
\url{https://doi.org/10.1007/978-3-030-59706-1}
\showDOI{\tempurl}


\bibitem[\protect\citeauthoryear{Christophides, Efthymiou, Palpanas, Papadakis,
  and Stefanidis}{Christophides et~al\mbox{.}}{2021}]%
        {Christophides2021EndToEnd}
\bibfield{author}{\bibinfo{person}{Vassilis Christophides},
  \bibinfo{person}{Vasilis Efthymiou}, \bibinfo{person}{Themis Palpanas},
  \bibinfo{person}{George Papadakis}, {and} \bibinfo{person}{Kostas
  Stefanidis}.} \bibinfo{year}{2021}\natexlab{}.
\newblock \showarticletitle{An Overview of End-to-End Entity Resolution for Big
  Data}.
\newblock \bibinfo{journal}{\emph{Comput. Surveys}} \bibinfo{volume}{53},
  \bibinfo{number}{6} (\bibinfo{year}{2021}), \bibinfo{pages}{127:1--127:42}.
\newblock
\urldef\tempurl%
\url{https://doi.org/10.1145/3418896}
\showDOI{\tempurl}


\bibitem[\protect\citeauthoryear{Crama and Spieksma}{Crama and
  Spieksma}{1992}]%
        {CramaSpieksma1992}
\bibfield{author}{\bibinfo{person}{Yves Crama} {and} \bibinfo{person}{Frits
  C.~R. Spieksma}.} \bibinfo{year}{1992}\natexlab{}.
\newblock \showarticletitle{Approximation algorithms for three-dimensional
  assignment problems with triangle inequalities}.
\newblock \bibinfo{journal}{\emph{European Journal of Operational Research}}
  \bibinfo{volume}{60}, \bibinfo{number}{3} (\bibinfo{year}{1992}),
  \bibinfo{pages}{273--279}.
\newblock
\urldef\tempurl%
\url{https://doi.org/10.1016/0377-2217(92)90078-N}
\showDOI{\tempurl}


\bibitem[\protect\citeauthoryear{Crescenzi, Angelis, Firmani, Mazzei, Merialdo,
  Piai, and Srivastava}{Crescenzi et~al\mbox{.}}{2021}]%
        {Crescenzi2021Alaska}
\bibfield{author}{\bibinfo{person}{Valter Crescenzi},
  \bibinfo{person}{Andrea~De Angelis}, \bibinfo{person}{Donatella Firmani},
  \bibinfo{person}{Maurizio Mazzei}, \bibinfo{person}{Paolo Merialdo},
  \bibinfo{person}{Federico Piai}, {and} \bibinfo{person}{Divesh Srivastava}.}
  \bibinfo{year}{2021}\natexlab{}.
\newblock \showarticletitle{Alaska: A Flexible Benchmark for Data Integration
  Tasks}.
\newblock \bibinfo{journal}{\emph{CoRR}}  \bibinfo{volume}{abs/2101.11259}
  (\bibinfo{year}{2021}).
\newblock


\bibitem[\protect\citeauthoryear{Dong and Srivastava}{Dong and
  Srivastava}{2015}]%
        {DongSrivastava2015BDI}
\bibfield{author}{\bibinfo{person}{Xin~Luna Dong} {and} \bibinfo{person}{Divesh
  Srivastava}.} \bibinfo{year}{2015}\natexlab{}.
\newblock \bibinfo{booktitle}{\emph{Big Data Integration}}.
\newblock \bibinfo{publisher}{Springer}.
\newblock
\urldef\tempurl%
\url{https://doi.org/10.1007/978-3-031-01853-4}
\showDOI{\tempurl}


\bibitem[\protect\citeauthoryear{Elmagarmid, Ipeirotis, and
  Verykios}{Elmagarmid et~al\mbox{.}}{2007}]%
        {Elmagarmid2007Survey}
\bibfield{author}{\bibinfo{person}{Ahmed~K. Elmagarmid},
  \bibinfo{person}{Panagiotis~G. Ipeirotis}, {and}
  \bibinfo{person}{Vassilios~S. Verykios}.} \bibinfo{year}{2007}\natexlab{}.
\newblock \showarticletitle{Duplicate Record Detection: A Survey}.
\newblock \bibinfo{journal}{\emph{IEEE Transactions on Knowledge and Data
  Engineering}} \bibinfo{volume}{19}, \bibinfo{number}{1}
  (\bibinfo{year}{2007}), \bibinfo{pages}{1--16}.
\newblock
\urldef\tempurl%
\url{https://doi.org/10.1109/TKDE.2007.250581}
\showDOI{\tempurl}


\bibitem[\protect\citeauthoryear{Fan, Jia, Li, and Ma}{Fan
  et~al\mbox{.}}{2009}]%
        {Fan2009MatchingRules}
\bibfield{author}{\bibinfo{person}{Wenfei Fan}, \bibinfo{person}{Xibei Jia},
  \bibinfo{person}{Jianzhong Li}, {and} \bibinfo{person}{Shuai Ma}.}
  \bibinfo{year}{2009}\natexlab{}.
\newblock \showarticletitle{Reasoning about Record Matching Rules}.
\newblock \bibinfo{journal}{\emph{Proceedings of the VLDB Endowment}}
  \bibinfo{volume}{2}, \bibinfo{number}{1} (\bibinfo{year}{2009}),
  \bibinfo{pages}{407--418}.
\newblock
\urldef\tempurl%
\url{https://doi.org/10.14778/1687627.1687674}
\showDOI{\tempurl}


\bibitem[\protect\citeauthoryear{Fellegi and Sunter}{Fellegi and
  Sunter}{1969}]%
        {fellegi1969theory}
\bibfield{author}{\bibinfo{person}{Ivan~P. Fellegi} {and}
  \bibinfo{person}{Alan~B. Sunter}.} \bibinfo{year}{1969}\natexlab{}.
\newblock \showarticletitle{A Theory for Record Linkage}.
\newblock \bibinfo{journal}{\emph{J. Amer. Statist. Assoc.}}
  \bibinfo{volume}{64}, \bibinfo{number}{328} (\bibinfo{year}{1969}),
  \bibinfo{pages}{1183--1210}.
\newblock


\bibitem[\protect\citeauthoryear{Gemmell, Rubinstein, and Chandra}{Gemmell
  et~al\mbox{.}}{2011}]%
        {GemmellRubinsteinChandra2011}
\bibfield{author}{\bibinfo{person}{Jim Gemmell}, \bibinfo{person}{Benjamin
  I.~P. Rubinstein}, {and} \bibinfo{person}{Ashok~K. Chandra}.}
  \bibinfo{year}{2011}\natexlab{}.
\newblock \bibinfo{booktitle}{\emph{Improving Entity Resolution with Global
  Constraints}}.
\newblock \bibinfo{type}{{T}echnical {R}eport} MSR-TR-2011-100.
  \bibinfo{institution}{Microsoft Research}.
\newblock
\showeprint[arxiv]{1108.6016}


\bibitem[\protect\citeauthoryear{Getoor and Machanavajjhala}{Getoor and
  Machanavajjhala}{2012}]%
        {GetoorM12tutorial}
\bibfield{author}{\bibinfo{person}{Lise Getoor} {and} \bibinfo{person}{Ashwin
  Machanavajjhala}.} \bibinfo{year}{2012}\natexlab{}.
\newblock \showarticletitle{Entity Resolution: Theory, Practice \& Open
  Challenges}.
\newblock \bibinfo{journal}{\emph{Proceedings of the VLDB Endowment}}
  \bibinfo{volume}{5}, \bibinfo{number}{12} (\bibinfo{year}{2012}),
  \bibinfo{pages}{2018--2019}.
\newblock
\urldef\tempurl%
\url{https://doi.org/10.14778/2367502.2367564}
\showDOI{\tempurl}


\bibitem[\protect\citeauthoryear{Guo, Berrill, Kulkarni, Belezko, and Luo}{Guo
  et~al\mbox{.}}{2023}]%
        {GuoBKBL23generic}
\bibfield{author}{\bibinfo{person}{Xiuzhan Guo}, \bibinfo{person}{Arthur
  Berrill}, \bibinfo{person}{Ajinkya Kulkarni}, \bibinfo{person}{Kostya
  Belezko}, {and} \bibinfo{person}{Min Luo}.} \bibinfo{year}{2023}\natexlab{}.
\newblock \bibinfo{title}{Another Generic Setting for Entity Resolution: Basic
  Theory}.
\newblock
\newblock
\showeprint[arxiv]{2303.06629}~[cs.AI]


\bibitem[\protect\citeauthoryear{Hassanzadeh, Chiang, Lee, and
  Miller}{Hassanzadeh et~al\mbox{.}}{2009}]%
        {Hassanzadeh2009Clustering}
\bibfield{author}{\bibinfo{person}{Oktie Hassanzadeh}, \bibinfo{person}{Fei
  Chiang}, \bibinfo{person}{Hyun~Chul Lee}, {and} \bibinfo{person}{Ren{\'e}e~J.
  Miller}.} \bibinfo{year}{2009}\natexlab{}.
\newblock \showarticletitle{Framework for Evaluating Clustering Algorithms in
  Duplicate Detection}.
\newblock \bibinfo{journal}{\emph{Proceedings of the VLDB Endowment}}
  \bibinfo{volume}{2}, \bibinfo{number}{1} (\bibinfo{year}{2009}),
  \bibinfo{pages}{1282--1293}.
\newblock
\urldef\tempurl%
\url{https://doi.org/10.14778/1687627.1687771}
\showDOI{\tempurl}


\bibitem[\protect\citeauthoryear{Hazan, Safra, and Schwartz}{Hazan
  et~al\mbox{.}}{2006}]%
        {HazanSafraSchwartz2006}
\bibfield{author}{\bibinfo{person}{Elad Hazan}, \bibinfo{person}{Shmuel Safra},
  {and} \bibinfo{person}{Oded Schwartz}.} \bibinfo{year}{2006}\natexlab{}.
\newblock \showarticletitle{On the complexity of approximating k-Set Packing}.
\newblock \bibinfo{journal}{\emph{Computational Complexity}}
  \bibinfo{volume}{15}, \bibinfo{number}{1} (\bibinfo{year}{2006}),
  \bibinfo{pages}{20--39}.
\newblock
\urldef\tempurl%
\url{https://doi.org/10.1007/s00037-006-0205-6}
\showDOI{\tempurl}


\bibitem[\protect\citeauthoryear{Hoepman}{Hoepman}{2004}]%
        {Hoepman2004}
\bibfield{author}{\bibinfo{person}{Jaap-Henk Hoepman}.}
  \bibinfo{year}{2004}\natexlab{}.
\newblock \bibinfo{title}{Simple Distributed Weighted Matchings}.
\newblock
\newblock
\showeprint[arxiv]{cs/0410047}


\bibitem[\protect\citeauthoryear{Huangfu and Hall}{Huangfu and Hall}{2018}]%
        {HuangfuHall2018HiGHS}
\bibfield{author}{\bibinfo{person}{Q. Huangfu} {and} \bibinfo{person}{J.~A.~J.
  Hall}.} \bibinfo{year}{2018}\natexlab{}.
\newblock \showarticletitle{Parallelizing the Dual Revised Simplex Method}.
\newblock \bibinfo{journal}{\emph{Mathematical Programming Computation}}
  \bibinfo{volume}{10}, \bibinfo{number}{1} (\bibinfo{year}{2018}),
  \bibinfo{pages}{119--142}.
\newblock
\urldef\tempurl%
\url{https://doi.org/10.1007/s12532-017-0130-5}
\showDOI{\tempurl}


\bibitem[\protect\citeauthoryear{Kammerdiner, Semenov, and
  Pasiliao}{Kammerdiner et~al\mbox{.}}{2022}]%
        {KammerdinerSP22map}
\bibfield{author}{\bibinfo{person}{Alla Kammerdiner},
  \bibinfo{person}{Alexander Semenov}, {and} \bibinfo{person}{Eduardo~L.
  Pasiliao}.} \bibinfo{year}{2022}\natexlab{}.
\newblock \showarticletitle{Multidimensional Assignment Problem for
  Multipartite Entity Resolution}.
\newblock \bibinfo{journal}{\emph{Journal of Global Optimization}}
  \bibinfo{volume}{84}, \bibinfo{number}{2} (\bibinfo{year}{2022}),
  \bibinfo{pages}{491--523}.
\newblock
\urldef\tempurl%
\url{https://doi.org/10.1007/s10898-022-01141-3}
\showDOI{\tempurl}


\bibitem[\protect\citeauthoryear{Karp}{Karp}{1972}]%
        {karp1972reducibility}
\bibfield{author}{\bibinfo{person}{Richard~M. Karp}.}
  \bibinfo{year}{1972}\natexlab{}.
\newblock \showarticletitle{Reducibility among Combinatorial Problems}.
\newblock In \bibinfo{booktitle}{\emph{Complexity of Computer Computations}},
  \bibfield{editor}{\bibinfo{person}{Raymond~E. Miller} {and}
  \bibinfo{person}{James~W. Thatcher}} (Eds.). \bibinfo{publisher}{Plenum
  Press}, \bibinfo{address}{New York}, \bibinfo{pages}{85--103}.
\newblock
\urldef\tempurl%
\url{https://doi.org/10.1007/978-1-4684-2001-2_9}
\showDOI{\tempurl}


\bibitem[\protect\citeauthoryear{Kejriwal}{Kejriwal}{2015}]%
        {Kejriwal2015SNSemanticWeb}
\bibfield{author}{\bibinfo{person}{Mayank Kejriwal}.}
  \bibinfo{year}{2015}\natexlab{}.
\newblock \showarticletitle{Sorted Neighborhood for the Semantic Web}. In
  \bibinfo{booktitle}{\emph{Proceedings of the {AAAI} Conference on Artificial
  Intelligence}}, Vol.~\bibinfo{volume}{29}.
\newblock
\urldef\tempurl%
\url{https://doi.org/10.1609/aaai.v29i1.9707}
\showDOI{\tempurl}


\bibitem[\protect\citeauthoryear{Kejriwal}{Kejriwal}{2021}]%
        {Kejriwal2021DNFBlocking}
\bibfield{author}{\bibinfo{person}{Mayank Kejriwal}.}
  \bibinfo{year}{2021}\natexlab{}.
\newblock \showarticletitle{Unsupervised {DNF} Blocking for Efficient Linking
  of Knowledge Graphs and Tables}.
\newblock \bibinfo{journal}{\emph{Information}} \bibinfo{volume}{12},
  \bibinfo{number}{3} (\bibinfo{year}{2021}), \bibinfo{pages}{134}.
\newblock
\urldef\tempurl%
\url{https://doi.org/10.3390/info12030134}
\showDOI{\tempurl}


\bibitem[\protect\citeauthoryear{Kejriwal}{Kejriwal}{2026}]%
        {Kejriwal2026Overview}
\bibfield{author}{\bibinfo{person}{Mayank Kejriwal}.}
  \bibinfo{year}{2026}\natexlab{}.
\newblock \bibinfo{title}{An Overview of Entity Resolution: From Classical
  Approaches to Large Language Models}.
\newblock \bibinfo{howpublished}{SSRN preprint}.
\newblock
\urldef\tempurl%
\url{https://doi.org/10.2139/ssrn.6174464}
\showDOI{\tempurl}


\bibitem[\protect\citeauthoryear{Kejriwal and Miranker}{Kejriwal and
  Miranker}{2013}]%
        {KejriwalMiranker2013ICDM}
\bibfield{author}{\bibinfo{person}{Mayank Kejriwal} {and}
  \bibinfo{person}{Daniel~P. Miranker}.} \bibinfo{year}{2013}\natexlab{}.
\newblock \showarticletitle{An Unsupervised Algorithm for Learning Blocking
  Schemes}. In \bibinfo{booktitle}{\emph{2013 {IEEE} 13th International
  Conference on Data Mining ({ICDM})}}. \bibinfo{publisher}{IEEE},
  \bibinfo{pages}{340--349}.
\newblock
\urldef\tempurl%
\url{https://doi.org/10.1109/ICDM.2013.60}
\showDOI{\tempurl}


\bibitem[\protect\citeauthoryear{Kejriwal and Miranker}{Kejriwal and
  Miranker}{2015a}]%
        {KejriwalMiranker2015DNFBSL}
\bibfield{author}{\bibinfo{person}{Mayank Kejriwal} {and}
  \bibinfo{person}{Daniel~P. Miranker}.} \bibinfo{year}{2015}\natexlab{a}.
\newblock \bibinfo{title}{A {DNF} Blocking Scheme Learner for Heterogeneous
  Datasets}.
\newblock
\newblock
\showeprint[arxiv]{1501.01694}~[cs.DB]


\bibitem[\protect\citeauthoryear{Kejriwal and Miranker}{Kejriwal and
  Miranker}{2015b}]%
        {KejriwalMiranker2015SNComplexity}
\bibfield{author}{\bibinfo{person}{Mayank Kejriwal} {and}
  \bibinfo{person}{Daniel~P. Miranker}.} \bibinfo{year}{2015}\natexlab{b}.
\newblock \bibinfo{title}{On the Complexity of Sorted Neighborhood}.
\newblock
\newblock
\showeprint[arxiv]{1501.01696}~[cs.CC]


\bibitem[\protect\citeauthoryear{Kejriwal and Miranker}{Kejriwal and
  Miranker}{2015c}]%
        {KejriwalMiranker2015JWS}
\bibfield{author}{\bibinfo{person}{Mayank Kejriwal} {and}
  \bibinfo{person}{Daniel~P. Miranker}.} \bibinfo{year}{2015}\natexlab{c}.
\newblock \showarticletitle{An Unsupervised Instance Matcher for Schema-Free
  {RDF} Data}.
\newblock \bibinfo{journal}{\emph{Journal of Web Semantics}}
  \bibinfo{volume}{35} (\bibinfo{year}{2015}), \bibinfo{pages}{102--123}.
\newblock
\urldef\tempurl%
\url{https://doi.org/10.1016/j.websem.2015.07.002}
\showDOI{\tempurl}


\bibitem[\protect\citeauthoryear{Konda, Das, C., Doan, Ardalan, Ballard, Li,
  Panahi, Zhang, Naughton, Prasad, Krishnan, Deep, and Raghavendra}{Konda
  et~al\mbox{.}}{2016}]%
        {Konda2016Magellan}
\bibfield{author}{\bibinfo{person}{Pradap Konda}, \bibinfo{person}{Sanjib Das},
  \bibinfo{person}{Paul Suganthan~G. C.}, \bibinfo{person}{AnHai Doan},
  \bibinfo{person}{Adel Ardalan}, \bibinfo{person}{Jeffrey~R. Ballard},
  \bibinfo{person}{Han Li}, \bibinfo{person}{Fatemah Panahi},
  \bibinfo{person}{Haojun Zhang}, \bibinfo{person}{Jeffrey~F. Naughton},
  \bibinfo{person}{Shishir Prasad}, \bibinfo{person}{Ganesh Krishnan},
  \bibinfo{person}{Rohit Deep}, {and} \bibinfo{person}{Vijay Raghavendra}.}
  \bibinfo{year}{2016}\natexlab{}.
\newblock \showarticletitle{Magellan: Toward Building Entity Matching
  Management Systems}.
\newblock \bibinfo{journal}{\emph{Proceedings of the VLDB Endowment}}
  \bibinfo{volume}{9}, \bibinfo{number}{12} (\bibinfo{year}{2016}),
  \bibinfo{pages}{1197--1208}.
\newblock
\urldef\tempurl%
\url{https://doi.org/10.14778/2994509.2994535}
\showDOI{\tempurl}


\bibitem[\protect\citeauthoryear{Lerm, Saeedi, and Rahm}{Lerm
  et~al\mbox{.}}{2021}]%
        {Lerm2021MSCDAP}
\bibfield{author}{\bibinfo{person}{Stefan Lerm}, \bibinfo{person}{Alieh
  Saeedi}, {and} \bibinfo{person}{Erhard Rahm}.}
  \bibinfo{year}{2021}\natexlab{}.
\newblock \showarticletitle{Extended Affinity Propagation Clustering for
  Multi-source Entity Resolution}. In
  \bibinfo{booktitle}{\emph{Datenbanksysteme f{\"u}r Business, Technologie und
  Web ({BTW} 2021)}} \emph{(\bibinfo{series}{Lecture Notes in Informatics})}.
  \bibinfo{publisher}{Gesellschaft f{\"u}r Informatik}.
\newblock


\bibitem[\protect\citeauthoryear{Li, Li, Suhara, Doan, and Tan}{Li
  et~al\mbox{.}}{2020}]%
        {Li2020Ditto}
\bibfield{author}{\bibinfo{person}{Yuliang Li}, \bibinfo{person}{Jinfeng Li},
  \bibinfo{person}{Yoshihiko Suhara}, \bibinfo{person}{AnHai Doan}, {and}
  \bibinfo{person}{Wang-Chiew Tan}.} \bibinfo{year}{2020}\natexlab{}.
\newblock \showarticletitle{Deep Entity Matching with Pre-Trained Language
  Models}.
\newblock \bibinfo{journal}{\emph{Proceedings of the VLDB Endowment}}
  \bibinfo{volume}{14}, \bibinfo{number}{1} (\bibinfo{year}{2020}),
  \bibinfo{pages}{50--60}.
\newblock
\urldef\tempurl%
\url{https://doi.org/10.14778/3421424.3421431}
\showDOI{\tempurl}


\bibitem[\protect\citeauthoryear{Mudgal, Li, Rekatsinas, Doan, Park, Krishnan,
  Deep, Arcaute, and Raghavendra}{Mudgal et~al\mbox{.}}{2018}]%
        {Mudgal2018DeepER}
\bibfield{author}{\bibinfo{person}{Sidharth Mudgal}, \bibinfo{person}{Han Li},
  \bibinfo{person}{Theodoros Rekatsinas}, \bibinfo{person}{AnHai Doan},
  \bibinfo{person}{Youngchoon Park}, \bibinfo{person}{Ganesh Krishnan},
  \bibinfo{person}{Rohit Deep}, \bibinfo{person}{Esteban Arcaute}, {and}
  \bibinfo{person}{Vijay Raghavendra}.} \bibinfo{year}{2018}\natexlab{}.
\newblock \showarticletitle{Deep Learning for Entity Matching: A Design Space
  Exploration}. In \bibinfo{booktitle}{\emph{Proceedings of the 2018
  International Conference on Management of Data (SIGMOD)}}.
  \bibinfo{pages}{19--34}.
\newblock
\urldef\tempurl%
\url{https://doi.org/10.1145/3183713.3196926}
\showDOI{\tempurl}


\bibitem[\protect\citeauthoryear{M{\"u}llner}{M{\"u}llner}{2011}]%
        {Mullner2011}
\bibfield{author}{\bibinfo{person}{Daniel M{\"u}llner}.}
  \bibinfo{year}{2011}\natexlab{}.
\newblock \bibinfo{title}{Modern hierarchical, agglomerative clustering
  algorithms}.
\newblock
\newblock
\showeprint[arxiv]{1109.2378}


\bibitem[\protect\citeauthoryear{Murtagh}{Murtagh}{1983}]%
        {Murtagh1983}
\bibfield{author}{\bibinfo{person}{Fionn Murtagh}.}
  \bibinfo{year}{1983}\natexlab{}.
\newblock \showarticletitle{A Survey of Recent Advances in Hierarchical
  Clustering Algorithms}.
\newblock \bibinfo{journal}{\emph{Comput. J.}} \bibinfo{volume}{26},
  \bibinfo{number}{4} (\bibinfo{year}{1983}), \bibinfo{pages}{354--359}.
\newblock


\bibitem[\protect\citeauthoryear{Narayan, Chami, Orr, and R{\'e}}{Narayan
  et~al\mbox{.}}{2022}]%
        {Narayan2022Foundation}
\bibfield{author}{\bibinfo{person}{Avanika Narayan}, \bibinfo{person}{Ines
  Chami}, \bibinfo{person}{Laurel Orr}, {and} \bibinfo{person}{Christopher
  R{\'e}}.} \bibinfo{year}{2022}\natexlab{}.
\newblock \showarticletitle{Can Foundation Models Wrangle Your Data?}
\newblock \bibinfo{journal}{\emph{Proceedings of the VLDB Endowment}}
  \bibinfo{volume}{16}, \bibinfo{number}{4} (\bibinfo{year}{2022}),
  \bibinfo{pages}{738--746}.
\newblock
\urldef\tempurl%
\url{https://doi.org/10.14778/3574245.3574258}
\showDOI{\tempurl}


\bibitem[\protect\citeauthoryear{Nentwig, Gro{\ss}, and Rahm}{Nentwig
  et~al\mbox{.}}{2016}]%
        {Nentwig2016Holistic}
\bibfield{author}{\bibinfo{person}{Markus Nentwig}, \bibinfo{person}{Anika
  Gro{\ss}}, {and} \bibinfo{person}{Erhard Rahm}.}
  \bibinfo{year}{2016}\natexlab{}.
\newblock \showarticletitle{Holistic Entity Clustering for Linked Data}. In
  \bibinfo{booktitle}{\emph{{IEEE} International Conference on Data Mining
  Workshops ({ICDMW} 2016)}}. \bibinfo{publisher}{IEEE},
  \bibinfo{pages}{194--201}.
\newblock
\urldef\tempurl%
\url{https://doi.org/10.1109/ICDMW.2016.0035}
\showDOI{\tempurl}


\bibitem[\protect\citeauthoryear{Newman}{Newman}{1942}]%
        {Newman1942}
\bibfield{author}{\bibinfo{person}{M.~H.~A. Newman}.}
  \bibinfo{year}{1942}\natexlab{}.
\newblock \showarticletitle{On Theories with a Combinatorial Definition of
  ``Equivalence''}.
\newblock \bibinfo{journal}{\emph{Annals of Mathematics}} \bibinfo{volume}{43},
  \bibinfo{number}{2} (\bibinfo{year}{1942}), \bibinfo{pages}{223--243}.
\newblock
\urldef\tempurl%
\url{https://doi.org/10.2307/1968867}
\showDOI{\tempurl}


\bibitem[\protect\citeauthoryear{Papadakis, Efthymiou, Thanos, and
  Hassanzadeh}{Papadakis et~al\mbox{.}}{2022}]%
        {Papadakis2022EDBT}
\bibfield{author}{\bibinfo{person}{George Papadakis}, \bibinfo{person}{Vasilis
  Efthymiou}, \bibinfo{person}{Emmanouil Thanos}, {and} \bibinfo{person}{Oktie
  Hassanzadeh}.} \bibinfo{year}{2022}\natexlab{}.
\newblock \showarticletitle{Bipartite Graph Matching Algorithms for Clean-Clean
  Entity Resolution: An Empirical Evaluation}. In
  \bibinfo{booktitle}{\emph{Proceedings of the 25th International Conference on
  Extending Database Technology ({EDBT} 2022)}}.
  \bibinfo{publisher}{OpenProceedings.org}.
\newblock
\urldef\tempurl%
\url{https://doi.org/10.48786/edbt.2022.41}
\showDOI{\tempurl}


\bibitem[\protect\citeauthoryear{Papadakis, Efthymiou, Thanos, Hassanzadeh, and
  Christen}{Papadakis et~al\mbox{.}}{2023}]%
        {Papadakis2023VLDBJ}
\bibfield{author}{\bibinfo{person}{George Papadakis}, \bibinfo{person}{Vasilis
  Efthymiou}, \bibinfo{person}{Emmanouil Thanos}, \bibinfo{person}{Oktie
  Hassanzadeh}, {and} \bibinfo{person}{Peter Christen}.}
  \bibinfo{year}{2023}\natexlab{}.
\newblock \showarticletitle{An analysis of one-to-one matching algorithms for
  entity resolution}.
\newblock \bibinfo{journal}{\emph{The {VLDB} Journal}} \bibinfo{volume}{32},
  \bibinfo{number}{6} (\bibinfo{year}{2023}), \bibinfo{pages}{1369--1400}.
\newblock
\urldef\tempurl%
\url{https://doi.org/10.1007/s00778-023-00791-3}
\showDOI{\tempurl}


\bibitem[\protect\citeauthoryear{Papadakis, Ioannou, Nieder{\'e}e, and
  Fankhauser}{Papadakis et~al\mbox{.}}{2011}]%
        {Papadakis2011CleanClean}
\bibfield{author}{\bibinfo{person}{George Papadakis},
  \bibinfo{person}{Ekaterini Ioannou}, \bibinfo{person}{Claudia Nieder{\'e}e},
  {and} \bibinfo{person}{Peter Fankhauser}.} \bibinfo{year}{2011}\natexlab{}.
\newblock \showarticletitle{Efficient Entity Resolution for Large Heterogeneous
  Information Spaces}. In \bibinfo{booktitle}{\emph{Proceedings of the Fourth
  ACM International Conference on Web Search and Data Mining (WSDM)}}.
  \bibinfo{pages}{535--544}.
\newblock
\urldef\tempurl%
\url{https://doi.org/10.1145/1935826.1935903}
\showDOI{\tempurl}


\bibitem[\protect\citeauthoryear{Papadakis, Skoutas, Thanos, and
  Palpanas}{Papadakis et~al\mbox{.}}{2021}]%
        {Papadakis2021Blocking}
\bibfield{author}{\bibinfo{person}{George Papadakis},
  \bibinfo{person}{Dimitrios Skoutas}, \bibinfo{person}{Emmanouil Thanos},
  {and} \bibinfo{person}{Themis Palpanas}.} \bibinfo{year}{2021}\natexlab{}.
\newblock \showarticletitle{Blocking and Filtering Techniques for Entity
  Resolution: A Survey}.
\newblock \bibinfo{journal}{\emph{Comput. Surveys}} \bibinfo{volume}{53},
  \bibinfo{number}{2} (\bibinfo{year}{2021}), \bibinfo{pages}{1--42}.
\newblock
\urldef\tempurl%
\url{https://doi.org/10.1145/3377455}
\showDOI{\tempurl}


\bibitem[\protect\citeauthoryear{Pires and Junior}{Pires and Junior}{2026}]%
        {Pires2026StrongMatchers}
\bibfield{author}{\bibinfo{person}{Luma C.~R. Pires} {and}
  \bibinfo{person}{Jorge R.~A. Junior}.} \bibinfo{year}{2026}\natexlab{}.
\newblock \showarticletitle{Strong Matchers, Weak Architecture: Towards
  Confidence Guided Global Consistency in {LLM}-based Record Linkage}. In
  \bibinfo{booktitle}{\emph{Anais do XLI Simp{\'o}sio Brasileiro de Banco de
  Dados ({SBBD} 2026)}}. \bibinfo{publisher}{Sociedade Brasileira de
  Computa{\c{c}}{\~a}o}, \bibinfo{pages}{903--909}.
\newblock
\urldef\tempurl%
\url{https://doi.org/10.5753/sbbd.2026.249478}
\showDOI{\tempurl}


\bibitem[\protect\citeauthoryear{Preis}{Preis}{1999}]%
        {Preis1999}
\bibfield{author}{\bibinfo{person}{Robert Preis}.}
  \bibinfo{year}{1999}\natexlab{}.
\newblock \showarticletitle{Linear Time 1/2-Approximation Algorithm for Maximum
  Weighted Matching in General Graphs}. In \bibinfo{booktitle}{\emph{STACS 99}}
  \emph{(\bibinfo{series}{LNCS})}, Vol.~\bibinfo{volume}{1563}.
  \bibinfo{publisher}{Springer}, \bibinfo{pages}{259--269}.
\newblock
\urldef\tempurl%
\url{https://doi.org/10.1007/3-540-49116-3_24}
\showDOI{\tempurl}


\bibitem[\protect\citeauthoryear{Reimers and Gurevych}{Reimers and
  Gurevych}{2019}]%
        {ReimersGurevych2019SBERT}
\bibfield{author}{\bibinfo{person}{Nils Reimers} {and} \bibinfo{person}{Iryna
  Gurevych}.} \bibinfo{year}{2019}\natexlab{}.
\newblock \showarticletitle{Sentence-{BERT}: Sentence Embeddings using
  {Siamese} {BERT}-Networks}. In \bibinfo{booktitle}{\emph{Proceedings of the
  2019 Conference on Empirical Methods in Natural Language Processing and the
  9th International Joint Conference on Natural Language Processing
  (EMNLP-IJCNLP)}}. \bibinfo{pages}{3980--3990}.
\newblock
\urldef\tempurl%
\url{https://doi.org/10.18653/v1/D19-1410}
\showDOI{\tempurl}


\bibitem[\protect\citeauthoryear{Sadinle and Fienberg}{Sadinle and
  Fienberg}{2013}]%
        {sadinle2013generalized}
\bibfield{author}{\bibinfo{person}{Mauricio Sadinle} {and}
  \bibinfo{person}{Stephen~E. Fienberg}.} \bibinfo{year}{2013}\natexlab{}.
\newblock \showarticletitle{A Generalized {Fellegi--Sunter} Framework for
  Multiple Record Linkage With Application to Homicide Record Systems}.
\newblock \bibinfo{journal}{\emph{J. Amer. Statist. Assoc.}}
  \bibinfo{volume}{108}, \bibinfo{number}{502} (\bibinfo{year}{2013}),
  \bibinfo{pages}{385--397}.
\newblock
\urldef\tempurl%
\url{https://doi.org/10.1080/01621459.2012.757231}
\showDOI{\tempurl}
\showeprint[arxiv]{1205.3217}


\bibitem[\protect\citeauthoryear{Saeedi, Nentwig, Peukert, and Rahm}{Saeedi
  et~al\mbox{.}}{2018a}]%
        {Saeedi2018FAMER}
\bibfield{author}{\bibinfo{person}{Alieh Saeedi}, \bibinfo{person}{Markus
  Nentwig}, \bibinfo{person}{Eric Peukert}, {and} \bibinfo{person}{Erhard
  Rahm}.} \bibinfo{year}{2018}\natexlab{a}.
\newblock \showarticletitle{Scalable Matching and Clustering of Entities with
  {FAMER}}.
\newblock \bibinfo{journal}{\emph{Complex Systems Informatics and Modeling
  Quarterly}} \bibinfo{number}{16} (\bibinfo{year}{2018}),
  \bibinfo{pages}{61--83}.
\newblock
\urldef\tempurl%
\url{https://doi.org/10.7250/csimq.2018-16.04}
\showDOI{\tempurl}


\bibitem[\protect\citeauthoryear{Saeedi, Peukert, and Rahm}{Saeedi
  et~al\mbox{.}}{2017}]%
        {Saeedi2017ADBIS}
\bibfield{author}{\bibinfo{person}{Alieh Saeedi}, \bibinfo{person}{Eric
  Peukert}, {and} \bibinfo{person}{Erhard Rahm}.}
  \bibinfo{year}{2017}\natexlab{}.
\newblock \showarticletitle{Comparative Evaluation of Distributed Clustering
  Schemes for Multi-source Entity Resolution}. In
  \bibinfo{booktitle}{\emph{Advances in Databases and Information Systems
  ({ADBIS} 2017)}} \emph{(\bibinfo{series}{Lecture Notes in Computer
  Science})}, Vol.~\bibinfo{volume}{10509}. \bibinfo{publisher}{Springer},
  \bibinfo{pages}{278--293}.
\newblock
\urldef\tempurl%
\url{https://doi.org/10.1007/978-3-319-66917-5_19}
\showDOI{\tempurl}


\bibitem[\protect\citeauthoryear{Saeedi, Peukert, and Rahm}{Saeedi
  et~al\mbox{.}}{2018b}]%
        {Saeedi2018CLIP}
\bibfield{author}{\bibinfo{person}{Alieh Saeedi}, \bibinfo{person}{Eric
  Peukert}, {and} \bibinfo{person}{Erhard Rahm}.}
  \bibinfo{year}{2018}\natexlab{b}.
\newblock \showarticletitle{Using Link Features for Entity Clustering in
  Knowledge Graphs}. In \bibinfo{booktitle}{\emph{The Semantic Web -- 15th
  International Conference, {ESWC} 2018}} \emph{(\bibinfo{series}{Lecture Notes
  in Computer Science})}, Vol.~\bibinfo{volume}{10843}.
  \bibinfo{publisher}{Springer}, \bibinfo{pages}{576--592}.
\newblock
\urldef\tempurl%
\url{https://doi.org/10.1007/978-3-319-93417-4_37}
\showDOI{\tempurl}


\bibitem[\protect\citeauthoryear{Saeedi, Peukert, and Rahm}{Saeedi
  et~al\mbox{.}}{2020}]%
        {Saeedi2020Incremental}
\bibfield{author}{\bibinfo{person}{Alieh Saeedi}, \bibinfo{person}{Eric
  Peukert}, {and} \bibinfo{person}{Erhard Rahm}.}
  \bibinfo{year}{2020}\natexlab{}.
\newblock \showarticletitle{Incremental Multi-source Entity Resolution for
  Knowledge Graph Completion}. In \bibinfo{booktitle}{\emph{The Semantic Web --
  17th International Conference, {ESWC} 2020}} \emph{(\bibinfo{series}{Lecture
  Notes in Computer Science})}, Vol.~\bibinfo{volume}{12123}.
  \bibinfo{publisher}{Springer}, \bibinfo{pages}{393--408}.
\newblock
\urldef\tempurl%
\url{https://doi.org/10.1007/978-3-030-49461-2_23}
\showDOI{\tempurl}


\bibitem[\protect\citeauthoryear{Sidl{\'o}, Moln{\'a}r, Luk{\'a}cs, and
  Bencz{\'u}r}{Sidl{\'o} et~al\mbox{.}}{2014}]%
        {SidloMLB14theoretical}
\bibfield{author}{\bibinfo{person}{Csaba~Istv{\'a}n Sidl{\'o}},
  \bibinfo{person}{Andr{\'a}s~J{\'o}zsef Moln{\'a}r},
  \bibinfo{person}{G{\'a}bor Luk{\'a}cs}, {and} \bibinfo{person}{Andr{\'a}s~A.
  Bencz{\'u}r}.} \bibinfo{year}{2014}\natexlab{}.
\newblock \showarticletitle{Theoretical foundations of entity resolution
  models}.
\newblock \bibinfo{journal}{\emph{Annales Universitatis Scientiarum
  Budapestinensis de Rolando E{\"o}tv{\"o}s Nominatae, Sectio Computatorica}}
  \bibinfo{volume}{43} (\bibinfo{year}{2014}), \bibinfo{pages}{39--55}.
\newblock
\urldef\tempurl%
\url{https://doi.org/10.71352/ac.43.039}
\showDOI{\tempurl}


\bibitem[\protect\citeauthoryear{Steorts, Hall, and Fienberg}{Steorts
  et~al\mbox{.}}{2016}]%
        {steorts2016bayesian}
\bibfield{author}{\bibinfo{person}{Rebecca~C. Steorts}, \bibinfo{person}{Rob
  Hall}, {and} \bibinfo{person}{Stephen~E. Fienberg}.}
  \bibinfo{year}{2016}\natexlab{}.
\newblock \showarticletitle{A {Bayesian} Approach to Graphical Record Linkage
  and Deduplication}.
\newblock \bibinfo{journal}{\emph{J. Amer. Statist. Assoc.}}
  \bibinfo{volume}{111}, \bibinfo{number}{516} (\bibinfo{year}{2016}),
  \bibinfo{pages}{1660--1672}.
\newblock
\urldef\tempurl%
\url{https://doi.org/10.1080/01621459.2015.1105807}
\showDOI{\tempurl}
\showeprint[arxiv]{1312.4645}


\bibitem[\protect\citeauthoryear{Sumengen, Rajagopalan, Citovsky, Simcha,
  Bachem, Mitra, Blasiak, Liang, and Kumar}{Sumengen et~al\mbox{.}}{2021}]%
        {Sumengen2021}
\bibfield{author}{\bibinfo{person}{Baris Sumengen}, \bibinfo{person}{Anand
  Rajagopalan}, \bibinfo{person}{Gui Citovsky}, \bibinfo{person}{David Simcha},
  \bibinfo{person}{Olivier Bachem}, \bibinfo{person}{Pradipta Mitra},
  \bibinfo{person}{Sam Blasiak}, \bibinfo{person}{Mason Liang}, {and}
  \bibinfo{person}{Sanjiv Kumar}.} \bibinfo{year}{2021}\natexlab{}.
\newblock \bibinfo{title}{Scaling Hierarchical Agglomerative Clustering to
  Billion-sized Datasets}.
\newblock
\newblock
\showeprint[arxiv]{2105.11653}


\bibitem[\protect\citeauthoryear{van Zuylen and Williamson}{van Zuylen and
  Williamson}{2009}]%
        {vanZuylenWilliamson2009}
\bibfield{author}{\bibinfo{person}{Anke van Zuylen} {and}
  \bibinfo{person}{David~P. Williamson}.} \bibinfo{year}{2009}\natexlab{}.
\newblock \showarticletitle{Deterministic Pivoting Algorithms for Constrained
  Ranking and Clustering Problems}.
\newblock \bibinfo{journal}{\emph{Mathematics of Operations Research}}
  \bibinfo{volume}{34}, \bibinfo{number}{3} (\bibinfo{year}{2009}),
  \bibinfo{pages}{594--620}.
\newblock
\urldef\tempurl%
\url{https://doi.org/10.1287/moor.1090.0385}
\showDOI{\tempurl}


\bibitem[\protect\citeauthoryear{Vatsalan, Christen, and Rahm}{Vatsalan
  et~al\mbox{.}}{2020}]%
        {Vatsalan2020Incremental}
\bibfield{author}{\bibinfo{person}{Dinusha Vatsalan}, \bibinfo{person}{Peter
  Christen}, {and} \bibinfo{person}{Erhard Rahm}.}
  \bibinfo{year}{2020}\natexlab{}.
\newblock \showarticletitle{Incremental clustering techniques for multi-party
  Privacy-Preserving Record Linkage}.
\newblock \bibinfo{journal}{\emph{Data \& Knowledge Engineering}}
  \bibinfo{volume}{128} (\bibinfo{year}{2020}), \bibinfo{pages}{101809}.
\newblock
\urldef\tempurl%
\url{https://doi.org/10.1016/j.datak.2020.101809}
\showDOI{\tempurl}


\bibitem[\protect\citeauthoryear{Whang, Benjelloun, and Garcia-Molina}{Whang
  et~al\mbox{.}}{2009}]%
        {WhangBG09negative}
\bibfield{author}{\bibinfo{person}{Steven~Euijong Whang}, \bibinfo{person}{Omar
  Benjelloun}, {and} \bibinfo{person}{Hector Garcia-Molina}.}
  \bibinfo{year}{2009}\natexlab{}.
\newblock \showarticletitle{Generic entity resolution with negative rules}.
\newblock \bibinfo{journal}{\emph{The {VLDB} Journal}} \bibinfo{volume}{18},
  \bibinfo{number}{6} (\bibinfo{year}{2009}), \bibinfo{pages}{1261--1277}.
\newblock
\urldef\tempurl%
\url{https://doi.org/10.1007/s00778-009-0136-3}
\showDOI{\tempurl}


\bibitem[\protect\citeauthoryear{Whang and Garcia-Molina}{Whang and
  Garcia-Molina}{2010}]%
        {WhangG10evolving}
\bibfield{author}{\bibinfo{person}{Steven~Euijong Whang} {and}
  \bibinfo{person}{Hector Garcia-Molina}.} \bibinfo{year}{2010}\natexlab{}.
\newblock \showarticletitle{Entity resolution with evolving rules}.
\newblock \bibinfo{journal}{\emph{Proceedings of the {VLDB} Endowment}}
  \bibinfo{volume}{3}, \bibinfo{number}{1-2} (\bibinfo{year}{2010}),
  \bibinfo{pages}{1326--1337}.
\newblock
\urldef\tempurl%
\url{https://doi.org/10.14778/1920841.1921004}
\showDOI{\tempurl}


\bibitem[\protect\citeauthoryear{Whang and Garcia-Molina}{Whang and
  Garcia-Molina}{2012}]%
        {WhangG12joint}
\bibfield{author}{\bibinfo{person}{Steven~Euijong Whang} {and}
  \bibinfo{person}{Hector Garcia-Molina}.} \bibinfo{year}{2012}\natexlab{}.
\newblock \showarticletitle{Joint Entity Resolution}. In
  \bibinfo{booktitle}{\emph{2012 IEEE 28th International Conference on Data
  Engineering ({ICDE})}}. \bibinfo{pages}{294--305}.
\newblock
\urldef\tempurl%
\url{https://doi.org/10.1109/ICDE.2012.119}
\showDOI{\tempurl}


\bibitem[\protect\citeauthoryear{Zhang, Rubinstein, and Gemmell}{Zhang
  et~al\mbox{.}}{2015}]%
        {Zhang2015Multipartite}
\bibfield{author}{\bibinfo{person}{Duo Zhang}, \bibinfo{person}{Benjamin I.~P.
  Rubinstein}, {and} \bibinfo{person}{Jim Gemmell}.}
  \bibinfo{year}{2015}\natexlab{}.
\newblock \showarticletitle{Principled Graph Matching Algorithms for
  Integrating Multiple Data Sources}.
\newblock \bibinfo{journal}{\emph{{IEEE} Transactions on Knowledge and Data
  Engineering}} \bibinfo{volume}{27}, \bibinfo{number}{10}
  (\bibinfo{year}{2015}), \bibinfo{pages}{2784--2796}.
\newblock
\urldef\tempurl%
\url{https://doi.org/10.1109/TKDE.2015.2426714}
\showDOI{\tempurl}


\end{thebibliography}
